\documentclass{informs3}
\OneAndAHalfSpacedXI
\usepackage{type1cm}
\usepackage{algorithm,algpseudocode}
\usepackage{booktabs,multirow,makecell,subfigure,placeins,enumerate}
\usepackage{natbib}
\usepackage[hidelinks]{hyperref}
\hypersetup{
  pdftitle={High-Dimensional Contextual Simulation Optimization: A Divide-and-Conquer Approach with Application to Distribution Inventory Systems},
  pdfauthor={Weiwei Fan, Jun Luo, Tong Wang, Xiaowei Zhang, Junkai Zhao}
}

\newcommand{\bz}{\mathbf{z}}
\newcommand{\bx}{\mathbf{x}}
\newcommand{\bk}{\mathbf{k}}
\newcommand{\mathbbm}[1]{\mathbf{#1}}
\bibpunct[, ]{(}{)}{,}{a}{}{,}
\def\bibfont{\small\baselineskip=15.5pt plus .6pt minus .5pt\relax}

\TheoremsNumberedThrough
\ECRepeatTheorems
\newtheorem{thm}{Theorem}
\newtheorem{prop}{Proposition}
\newtheorem{assu}{Assumption}
\EquationsNumberedThrough
\let\finishproof\endproof
\renewcommand{\endproof}{\unskip\nobreak\hfill$\Box$\finishproof}

\RUNAUTHOR{Fan et al.}
\RUNTITLE{High-Dimensional Contextual Simulation Optimization}
\RRHFirstLine{}
\LRHFirstLine{}
\newcommand{\paperhead}{{\bfseries\theRUNAUTHOR}\enspace{\itshape\theRUNTITLE}}
\RRHSecondLine{\paperhead}
\LRHSecondLine{\paperhead}
\ECRRHSecondLine{Supplement to \paperhead}
\ECLRHSecondLine{Supplement to \paperhead}
\renewcommand{\HOOKtop}{\vspace*{-19pt}}
\renewcommand{\HOOKc}{\vspace*{-20pt}}
\renewcommand{\EMAIL}[1]{\mbox{\href{mailto:#1}{\fontencoding{T1}\fontfamily{lmr}\selectfont\detokenize{#1}}}}
\begin{document}
\TITLE{High-Dimensional Contextual Simulation Optimization:\\ A Divide-and-Conquer Approach\\ with Application to Distribution Inventory Systems}

\ARTICLEAUTHORS{%
\AUTHOR{Weiwei Fan}
\AFF{Advanced Institute of Business, School of Economics and Management, Tongji University, \EMAIL{wfan@tongji.edu.cn}}
\AUTHOR{Jun Luo}
\AFF{Antai College of Economics and Management, Shanghai Jiao Tong University, \EMAIL{jluo_ms@sjtu.edu.cn}}
\AUTHOR{Tong Wang}
\AFF{Department of Decision Analytics and Operations, College of Business, City University of Hong Kong, \EMAIL{twang533@cityu.edu.hk}}
\AUTHOR{Xiaowei Zhang}
\AFF{Department of Industrial Engineering and Decision Analytics,\\ The Hong Kong University of Science and Technology, \EMAIL{xiaoweiz@ust.hk}}
\AUTHOR{Junkai Zhao}
\AFF{Business School, Sichuan University, \EMAIL{zhaojunkai@scu.edu.cn}}
} %

\ABSTRACT{%
Motivated by replenishment planning for a large e-commerce company in China, we study high-dimensional contextual simulation optimization. We use stochastic kriging (SK) to learn a cost surface from offline simulations and optimize it for each observed context. However, high dimensionality raises both the simulation effort needed to learn the surface and the computational cost of fitting it. To reduce fitting costs, we divide the simulation budget among processors, fit a local SK model on each, and average their predictions. We then assess the sample efficiency of this divide-and-conquer estimator. As a benchmark, we derive an upper bound on the expected optimality gap (E-OptGap) for a single SK model fitted under the same total simulation budget. We show that two simple adjustments, rescaling the local covariance and reallocating context and decision samples, yield an E-OptGap bound of the same order as the full-data benchmark. The guarantee holds provided that the number of processors grows at a suitable rate relative to the simulation budget. Under this allocation, each processor uses fewer context samples than the full-data model, while its number of decision points remains of the same order as in the full-data design. Experiments on a test function and multi-echelon inventory systems show that partitioning can substantially reduce computation while maintaining decision quality, highlighting the value of matching parallel scale to the simulation budget and network complexity.
}%


\maketitle

\section{Introduction}\label{sec: intro}

This paper takes a simulation optimization (SO) perspective to study the replenishment control in distribution inventory systems, which play a central role in the cost efficiency and service performance of modern supply chains \citep{song2023research}. Our study is motivated by a collaboration with a leading e-commerce company in China that seeks a fast and effective way to optimize replenishment policies across its nationwide distribution network. Such systems involve fixed ordering costs, random supply lead times, and lost sales when demand cannot be met. Across a multi-echelon network of warehouses and retailers, replenishment decisions interact both across locations and over time. These interactions, together with multiple sources of uncertainty, lead to a non-convex, multi-period cost function that may be difficult to optimize using classical dynamic programming. Analytical approaches, including asymptotic analysis and approximation algorithms \citep{goldberg2021survey}, offer useful insights but provide limited guidance for the full range of operating conditions considered here. Designing  effective replenishment rules for these settings remains challenging.

We approach this challenge from a different angle. Rather than pursuing structural characterizations of the optimal policy, we focus on a practical and widely used class of controls, such as
$(s,S)$ policies, and use SO to determine their parameters. More broadly, our goal is to develop a framework for finding optimal solutions within a chosen policy class, even when the underlying optimization problem is highly non-convex.
Simulation captures the effects of fixed ordering costs, random lead times, and lost sales without requiring a tractable analytical model of the expected cost. Using these simulated costs to guide policy selection provides a practical basis for optimizing replenishment decisions in complex distribution systems.

However, applying SO to a large distribution system faces two related manifestations of the curse of dimensionality. First, the decision dimension grows with the network, as replenishment parameters must be chosen for every warehouse. Second, product heterogeneity requires these parameters to vary across operating conditions. A distribution network may serve millions of stock-keeping units (SKUs) with substantially different demand patterns and lead times, so a common set of policy parameters is unlikely to perform well for all products. We represent the relevant product and operating characteristics by a \textit{context} and seek a policy tailored to each observed context. Describing these characteristics may require many contextual variables, while optimizing separately for every context entails substantial repeated simulation. An effective method must therefore accommodate both a large decision space and variation across contexts.

These challenges place the inventory problem within a broader class of \textit{high-dimensional contextual simulation optimization (CSO)}. CSO seeks a context-dependent decision rule that minimizes the objective which must be estimated through simulation. We regard a CSO problem as high-dimensional when the context space, the decision space, or their joint space has many dimensions. Solving such problems requires two forms of efficiency. Sample efficiency delivers high-quality decisions from a limited simulation budget, whereas computational efficiency keeps model construction and optimization tractable. Although motivated by distribution inventory management, the same structure appears in personalized decision-making problems such as portfolio optimization \citep{Elmachtoub2022smart} and revenue management \citep{hu2022fast}. High-dimensional CSO therefore raises methodological questions of broad interest to the simulation community.

Surrogate-based SO provides a natural starting point for meeting these requirements \citep{hong2021surrogate,shen2021ranking,li2023convergence}. We use stochastic kriging (SK), a Gaussian process (GP) method for noisy simulation output, to pool offline simulations across selected context--decision pairs and learn a response surface over their joint space. The posterior mean represents nonlinear relationships, while the kernel incorporates prior information such as smoothness and the posterior variance quantifies predictive uncertainty. For a new context, we optimize the fitted surface over the decision variables without additional simulation. This predict-then-optimize (PTO) framework reuses simulation information across contexts, reducing the need for separate simulation studies as product variety grows and supporting decisions for contexts not observed during training.

Learning such a surrogate in high dimensions often requires a large simulation budget, making model fitting computationally demanding. With \(n\) simulation observations, standard dense-matrix factorization in SK requires \(\mathcal{O}(n^3)\) operations. A natural way to alleviate this computational burden is through parallel computing. In particular, a divide-and-conquer approach distributes the simulation budget among processors, fits local SK models in parallel, and averages their predictions. This approach, however, raises a fundamental statistical challenge. For a given simulation budget, increasing the number of processors reduces the amount of information available to each local model, potentially compromising the quality of the resulting decisions. We therefore seek to develop a parallel SK method that reduces fitting costs while preserving the decision-quality guarantee of the full-data estimator.

CSO also introduces a challenge for surrogate modeling. A unified surrogate avoids fitting a separate model for every context, but it places context and decision variables in the same input space. Their roles are fundamentally different. Contexts are drawn from an exogenous distribution, whereas decision points are selected by the experimenter. For each new context, we select the decision with the lowest predicted cost. A surrogate with small average prediction error can still recommend poor decisions if its errors change the ranking of alternatives. We therefore evaluate decision quality by the expected optimality gap (E-OptGap). To bound the E-OptGap, we examine the maximum absolute prediction error over decisions for each context and then average it over contexts. Both the sampling strategy and the theoretical analysis must exploit this context--decision asymmetry.

\subsection{Contributions}
Motivated by these challenges, we develop an SK-based CSO framework that coordinates simulation budget allocation and distributed surrogate estimation. The analysis connects decision quality to coverage of the decision space, sampling of the context space, and the number of local models. Our main contributions are as follows:

First, we derive a theoretical E-OptGap upper bound for SK-based CSO with decoupled context and decision sampling. The bound evaluates the quality of the decisions obtained by optimizing the surrogate and quantifies how this quality depends on the simulation budget and problem dimensions. By separating the effects of context and decision sampling, it also allows us to derive an explicit rule for allocating a fixed budget between them. With a regular decision grid, this allocation minimizes the order of the bound and yields the convergence-rate guarantee \(\mathcal O_{\mathbb P_0}(n^{-v/(2v+d_\bx+d_\bz)}\sqrt{\log n})\), where $v>1$ is the common Mat\'ern kernel smoothness parameter. For fixed kernel smoothness, increasing either the context or decision dimension reduces the polynomial decay exponent of the E-OptGap upper bound.

Second, we develop a divide-and-conquer SK estimator to reduce the computational cost of model fitting. With the simulation budget divided equally among $m$ processors, the total cost of dense matrix factorization falls from \(\mathcal O(n^3)\) to \(\mathcal O(n^3/m^2)\). The challenge is that each processor must now sample fewer contexts, fewer decision points, or both. Without further adjustment, either reduction weakens the corresponding term in the E-OptGap bound. We show that scaling the local covariance can offset the effect of fewer contexts on the leading context term, whereas the decision term depends directly on the number of decision points. Guided by this asymmetry, we scale the local covariance by $c_m\asymp m$ and coordinate the local sample allocation. These two simple adjustments suffice to match the order of the full-data E-OptGap bound, including its logarithmic factor, provided $m=o(n^{2v/(2v+d_\bx+d_\bz)}/\log n)$.

Third, we demonstrate the practical value of the framework for replenishment decisions in multi-echelon inventory systems with lost sales or backlogging. The surrogate reuses offline simulations across operating contexts and recommends replenishment policies without additional simulation at decision time. In the 20-dimensional lost-sales study, a budget of only $2.5\times10^4$ with four local models yields lower mean costs than two benchmarks (i.e., a moment-based PTO heuristic of \cite{liu2023ai} for the collaborating company, and the simultaneous perturbation stochastic approximation (SPSA) algorithm in \cite{spall1992multivariate}), and the total time is about $92\%$ lower than that of SPSA. Experiments across six backlogging networks further show that the benefits of parallelization depend on both the simulation budget and network complexity: larger and deeper networks are more sensitive to dividing a limited budget among many local models. These findings guide the choice of parallel scale when using simulation to support replenishment decisions across heterogeneous products.

\subsection{Literature Review}

CSO has attracted growing interest as a framework for
supporting context-dependent decisions through simulation.
A closely related field is contextual stochastic optimization, which also seeks to minimize expected cost conditional on the observed context (see \cite{sadana2025survey} for a survey). In many formulations of contextual stochastic optimization, the cost is a known function of the decision and the uncertain inputs, whose conditional distribution can be estimated from historical data~\citep{bertsimas2020predictive,ban2019big}.
In CSO, by contrast, the objective function typically lacks
a tractable analytical expression and is estimated through
noisy and expensive
simulations~\citep{zhou2026decision},
potentially introducing modeling uncertainty beyond
simulation noise.

A central question in CSO is how to make efficient use of
a limited simulation budget to identify high-quality
decisions across contexts.
One major stream of research addresses this question in
the setting of ranking and selection with covariates,
where the goal is to select the best alternative from a
finite set for each realized context. Early work learns each alternative's mean performance as a function of covariates and allocates simulation budget to improve the probability of correct selection. For example, \cite{shen2021ranking} develop frequentist procedures under linear performance models, and \cite{li2018data} extend this framework to high-dimensional covariate spaces through sparse modeling. Other studies use Bayesian metamodels, particularly Gaussian process regression and stochastic kriging, to sequentially allocate simulation effort across context-alternative pairs~\citep{hu2017sequential,ding2022knowledge,li2023convergence,cakmak2024contextual,zhang2024efficient}. More recently, classification-based approaches use offline ranking-and-selection procedures to label good alternatives at sampled covariate values and train classifiers to recommend alternatives for future contexts~\citep{keslin2022classification,keslin2025ranking}. These studies advance contextual selection, but their focus on finite sets of explicitly enumerated alternatives limits direct applicability to CSO with large discrete or continuous decision spaces.

Beyond ranking-and-selection problems, recent work has studied CSO with more general decision spaces under the offline-simulation-online-application paradigm, using models learned from offline simulations to support fast online decisions~\citep{hong2019offline}. Existing approaches broadly follow two paradigms. The first adopts a surrogate-based PTO framework: it learns an objective surrogate over the joint context--decision space and optimizes it for each observed context~\citep{hong2021surrogate}. Related work includes SK-based performance prediction and selection among finite alternatives~\citep{gao2019rate}, while the broader predictive optimization literature incorporates downstream decision losses into predictive model training~\citep{Elmachtoub2022smart}. The second paradigm, optimize-then-predict (OTP), learns a context-to-solution mapping from optimization results obtained offline at selected covariate values. For continuous CSO, \citet{zhang2021neural} use neural networks to approximate this mapping, while \citet{luo2024reliable} develop $k$-nearest-neighbor methods with optimality-gap convergence guarantees under strong convexity and exact offline optimizers. Allowing inexact offline solutions, \citet{lin2025contextual} account for their bias and variance and derive optimality-gap convergence rates and budget allocation rules under strong convexity.

These studies advance context-dependent decision making, including settings with inexact offline solutions. Our work addresses the joint challenges of simulation-budget
allocation and computational scalability when both context and decision spaces are high-dimensional. We develop a surrogate-based CSO framework that exploits the distinct roles of exogenous contexts and controllable decisions to coordinate sampling and distributed estimation while preserving the full-data optimality-gap convergence-rate bound.

Our inventory application also connects this work to the literature on multi-echelon replenishment. Building on \citet{clark1960optimal}, subsequent research has developed heuristics and approximation methods to address the computational difficulty of inventory control. Examples include methods for systems with backlogged demand~\citep{marklund2012lower,rong2017heuristics}, lost sales~\citep{nambiar2021dynamic,miao2022asymptotically}, and fixed setup costs~\citep{zhu2021technical}. These methods exploit inventory structure to derive
tractable policies and performance guarantees.

Learning-based methods offer another way to construct inventory policies when analytical solutions are difficult to obtain. \citet{gijsbrechts2022can} evaluate deep reinforcement learning across lost-sales, dual-sourcing, and multi-echelon problems.
\citet{liu2025multi} coordinate replenishment decisions through centralized training and decentralized execution, while \citet{liu2023deep} use simulation feedback to train policies for large-scale inventory systems. Other approaches learn ordering decisions from observed features: \citet{qi2023practical} develop an end-to-end model without explicitly estimating demand or lead-time distributions, and \citet{chen2024deep} use deep stacking kernel models with Lagrangian relaxation to handle constraints across items and retailers.

Our approach complements existing inventory replenishment methods by optimizing  a parameterized inventory policy class through a surrogate learned across operating contexts. The analysis relates decision quality to simulation budget and problem dimensions, and identifies conditions under which distributed fitting preserves the full-data optimality-gap convergence-rate bound.

\subsection{Notation and Organization}
To state our convergence results, we use the following standard asymptotic notation as $n\to\infty$. For deterministic sequences $a_n$ and $b_n>0$, we write $a_n=\mathcal O(b_n)$ if $|a_n|/b_n$ is eventually bounded, and $a_n=o(b_n)$ if $a_n/b_n\to0$. For positive sequences, $a_n\asymp b_n$ means that $a_n/b_n$ is eventually bounded above and bounded away from zero. We write $X_n=\mathcal O_{\mathbb P}(r_n)$ if $X_n/r_n$ is bounded in probability under $\mathbb P$, where $r_n>0$. In our theoretical analysis, $\mathbb P_0$ denotes the joint law of the objective function, sampled contexts, and simulation noises.

The remainder of the paper is organized as follows. Section~\ref{sec: cso_problem} formulates the CSO problem motivated by a distribution inventory application and introduces technical assumptions. Section~\ref{sec: parallel_sk_cso} develops the divide-and-conquer SK-based CSO framework, its sampling design, and a hybrid extension, and defines the decision-quality criterion. Section~\ref{sec: sample_efficiency_insights} establishes the full-data and divide-and-conquer sample-efficiency bounds and explains how covariance scaling, sample allocation, and parallel growth can preserve the full-data upper-bound order.
Section~\ref{sec: numerical_study} reports numerical experiments, and Section~\ref{sec: conclusion} concludes. The online supplement collects technical proofs and additional numerical results.

\section{Problem Description}
\label{sec: cso_problem}

Decision-making under uncertainty often involves minimizing a cost function $F(\bz;Y)$ that depends on a decision variable $\bz$ and a random variable $Y$.
In inventory management, for example, $\bz$ may specify a replenishment policy, while $Y$ represents uncertain demand across an inventory network. The distribution of $Y$ may vary with contextual information, such as product type and geographic location. Let $\mathbf X$ denote the random context and $\bx$ its observed value.
We seek a context-dependent optimal decision, defined by
\begin{equation}\label{eqn: CSO}
    \bz^*(\bx)=\underset{\bz\in \mathcal{Z}}{\arg\min}\ \{f(\bz;\bx):=\mathbb{E}_Y\left[F(\bz;Y)|\mathbf{X}=\bx\right]\}, \ \mbox{ for }\bx\in\mathcal{X},
\end{equation}
where $\mathcal{Z}\subseteq\mathbb{R}^{d_\bz}$ and $\mathcal{X}\subseteq\mathbb{R}^{d_\bx}$ are closed boxes with dimensions $d_\bz\geq1$ and $d_\bx\geq 1$, respectively.
For notational simplicity, we assume that $\bz^*(\bx)$ is unique for each $\bx\in\mathcal{X}$.

\subsection{Leading Example: Distribution Inventory Systems}
\label{sec: inventory_application}

Our study is motivated by a distribution inventory problem arising from our collaboration with one of China's largest e-commerce platforms. The platform manages a large product portfolio through a common distribution network and selects replenishment parameters for each product. Policy costs reflect fixed ordering costs, lost sales, random lead times, and competition among downstream warehouses for upstream inventory. Because these interactions preclude tractable analytical evaluation, candidate policies must be evaluated via simulation.

The core operational challenge lies in scaling this simulation-based optimization across a large product portfolio. Products face different demand environments and therefore require different replenishment parameters. However, optimizing each product in isolation discards related information and repeats similar simulation experiments. An effective approach must therefore tailor policies to individual products, share information across products, and remain computationally tractable as the portfolio and distribution network grow. We first use the platform's demand data to identify a context that supports such information sharing, and then formulate the inventory decision as a CSO problem.

\subsubsection{Encoding Product Heterogeneity into Contexts.}
\label{subsec: inventory_context}

\begin{figure}[!t]
    \centering
    \subfiguretopcaptrue
    \setlength{\subfigcapskip}{2pt}
    \setlength{\subfigcaptopadj}{0pt}
    \subfigure[Demand characteristics.\label{Taylor}]{%
        \begin{minipage}[t]{0.48\textwidth}
            \centering
            \includegraphics[width=\linewidth]{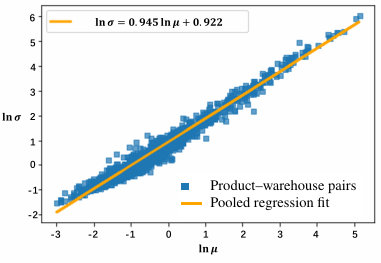}
        \end{minipage}%
    }
    \hfill
    \subfigure[Network structure.\label{system_fig}]{%
        \begin{minipage}[t]{0.48\textwidth}
            \centering
            \includegraphics[width=\linewidth]{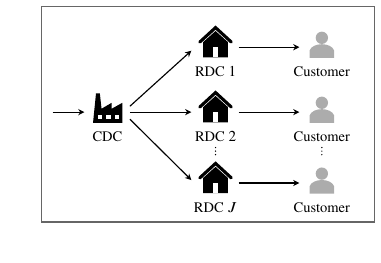}
        \end{minipage}%
    }
    \caption{Description of the distribution inventory network.}
\end{figure}

Effective information sharing depends on how products are represented. The context must distinguish products that require different policies without obscuring the common structure that allows one product to inform another. Demand data help identify which characteristics need to be represented separately. To illustrate, Figure~\ref{Taylor} examines 180 days of daily demand across 2,272 product--warehouse pairs from the collaborating platform, plotting the empirical log-mean and log-standard deviation $(\ln\mu,\ln\sigma)$ for each pair (blue squares) alongside the pooled regression fit (orange line).

The data reveal both substantial heterogeneity and a common pattern. Demand means and standard deviations vary widely across product--warehouse pairs, making a single replenishment policy unlikely to perform uniformly well. At the same time, the fitted relation $\ln\sigma=0.945\ln\mu+0.922$ shows that the two demand characteristics are systematically related. This empirical relationship motivates a parsimonious simulator calibration: we use the demand means across the $J$ regional distribution centers (RDCs), $\bx=(\mu_1,\ldots,\mu_J)$, as the context and determine demand standard deviations through the fitted relation. More generally, additional operational features, such as lead-time distributions or cost coefficients, should also be incorporated into the context whenever they vary across products independently of demand means and materially affect policy performance.

\subsubsection{CSO Formulation.}
\label{subsec: inventory_model}

With products represented by their contexts, the portfolio gives rise to a family of policy-selection problems under a common inventory model. We now describe this model for a representative product; varying its context yields the corresponding problems for all other products.

For each SKU, the platform operates a finite-horizon, periodic-review system with one central distribution center (CDC), indexed by $0$, and $J$ RDCs, indexed by $j=1,\ldots,J$. The CDC receives stock from an outside supplier and replenishes the RDCs, which serve customer demand, as illustrated in Figure~\ref{system_fig}.

Replenishment decisions are coupled across locations and over time. Because all RDCs draw inventory from the same CDC, a request from one RDC affects the inventory available to the others. Random lead times propagate the effects of current decisions into future periods, and fixed ordering costs create order-placement thresholds. These interactions leave no convenient closed-form expression for expected cost and make product-by-product policy search simulation-intensive.

Before selecting a policy, the platform observes the product context $\bx\in\mathcal{X}$, while future demand and lead times remain uncertain. We focus on stationary $(s,S)$ policies, parameterized by a reorder point and an order-up-to level at each location~\citep{axsater2015inventory}. Letting $T$ denote the number of periods in the planning horizon and $\xi$ denote a random sample path of demand and lead times, we write $F(\bz;Y)=C_T(\bz;\bx,\xi)$ for the resulting total holding, lost-sales, fixed-ordering, and variable-ordering cost, which is evaluated by a simulator that captures network-wide inventory interactions (see Section~\ref{app:inventory_dynamics} for the complete model specification). Over a common feasible domain $\mathcal{Z}$, the product-level policy-selection problem is
\begin{equation}
\label{eqn: inventory_cso_problem}
    \bz^*(\bx)\in\arg\min_{\bz\in\mathcal{Z}} \mathbb{E}[C_T(\bz;\bx,\xi)\mid\mathbf{X}=\bx].
\end{equation}

Under this representation, expanding the network increases both the decision dimension, $d_\bz=2(J+1)$, and the context dimension, $d_\bx=J$. Including additional product characteristics further increases the context dimension. A larger product portfolio, by contrast, creates more policy-selection problems without necessarily increasing either dimension. The convergence results in Section~\ref{sec: sample_efficiency_insights} quantify how each source affects the simulation budget required for accurate policy selection.

Although presented for $(s,S)$ policies, \eqref{eqn: inventory_cso_problem} readily accommodates other finite-dimensional policy classes, such as base-stock policies, by modifying the decision vector and simulator. Section~\ref{sec: numerical_study} evaluates the framework across inventory settings with different network sizes and policy classes.

\subsection{Surrogate-Based CSO and High-Dimensional Challenges}
\label{subsec: sk_challenges}

Because the objective function $f(\bz;\bx)$ in \eqref{eqn: CSO} is generally unavailable in closed form, we adopt a PTO framework. We use offline simulation observations at selected decision--context pairs to construct a surrogate $\hat{f}(\bz;\bx)$, and then minimize this surrogate to approximate the solution of \eqref{eqn: CSO}:
\begin{equation}\label{def:approximate}
    \hat{\bz}^*(\bx)=\arg\min_{\bz\in \mathcal{Z}}\ \hat{f}(\bz;\bx), \qquad \mbox{ for } \bx\in\mathcal{X}.
\end{equation}
We refer to this approach as surrogate-based CSO.

Central to this framework is the choice of surrogate model. In this paper, we employ stochastic kriging (SK), also known as Gaussian process (GP) regression, to construct $\hat{f}$. Suppose that we run simulations at $n$ decision--context pairs and denote the noisy output at $(\bz_i,\bx_i)$ by $\hat{f}_i$, for $i=1,2,\dots,n$. These observations form the dataset $\mathcal{D}_n := \{ (\bz_i, \bx_i, \hat{f}_i) : i = 1, \dots, n \}$. SK models the unknown function $f$ as a realization of a zero-mean GP with covariance function $k(\cdot,\cdot)$. Conditional on $\mathcal{D}_n$, the predictive distribution at a new input $(\bz,\bx)$ is Gaussian:
\begin{equation}\label{eqn:f_normal}
    f(\bz;\bx)\mid \mathcal{D}_n \sim \mathcal{N}\!\left(\mu_n(\bz,\bx),\,\sigma_n^2(\bz,\bx)\right),
\end{equation}
where the posterior mean and variance are given by
\begin{equation}\label{eqn:SK_mu_sigma}
\begin{aligned}
    \mu_n(\bz,\bx) &= \bk_n^\top(\bz,\bx)\left(K_n+\sigma^2 \mathbf{I}\right)^{-1}\hat{\mathbf{f}}_n, \\
    \sigma_n^2(\bz,\bx) &= k\big((\bz,\bx),(\bz,\bx)\big)
    - \bk_n^\top(\bz,\bx)\left(K_n+\sigma^2 \mathbf{I}\right)^{-1}\bk_n(\bz,\bx).
\end{aligned}
\end{equation}
Here, $\sigma^2$ denotes the simulation noise variance, $\hat{\mathbf{f}}_n=(\hat{f}_1,\ldots,\hat{f}_n)^\top$, $\bk_n(\bz,\bx)$ is the covariance vector between $(\bz,\bx)$ and the sampled inputs $\{(\bz_i,\bx_i): i=1,2,\dots,n\}$, and $K_n$ is the $n\times n$ covariance matrix with $(i,j)$th entry $k((\bz_i,\bx_i),(\bz_j,\bx_j))$. We use the posterior mean as the surrogate, $\hat{f}(\bz;\bx) := \mu_n(\bz,\bx)$.

While SK is well suited to low-dimensional settings \citep{hong2021surrogate}, CSO problems in practice can quickly become high-dimensional. For example, in the distribution inventory problem of Section~\ref{sec: inventory_application}, having $J=6$ RDCs already yields a 20-dimensional CSO problem ($d_\bz = 14$ and $d_\bx=6$). High-dimensional CSO presents two major challenges for SK. The first is \textit{sample complexity}: as the joint dimension $d_\bz+d_\bx$ grows, achieving a given level of decision quality generally requires more simulation observations and hence greater simulation cost. The larger dataset also creates the second challenge, \textit{computational complexity}: computing the posterior mean and variance in \eqref{eqn:SK_mu_sigma} requires inverting the $n\times n$ covariance matrix $K_n+\sigma^2\mathbf{I}$, which incurs $\mathcal{O}(n^3)$ operations. The objective of this study is to develop a surrogate modeling approach that is both sample-efficient and computationally scalable.

\subsection{Technical Assumptions}

To analyze the theoretical performance of our surrogate-based approach, we impose two standard regularity assumptions on the simulation observations and the true objective function $f(\bz;\bx)$.

\begin{assu}\label{assu: gaussian}
    (\textbf{Gaussian Simulation Noise}) Each simulation observation at $(\bz,\bx)$ has the form $\hat{f}(\bz;\bx)=f(\bz;\bx)+\epsilon$, where $\epsilon\sim\mathcal{N}(0,\sigma^2)$ and $\sigma^2>0$ is constant. The noises are independent across simulation runs and independent of $f$ and the sampled contexts.
\end{assu}

\begin{assu}\label{assu: bounded_gradient}
    (\textbf{Lipschitz Continuity}) The function $f(\bz;\bx)$ is almost surely Lipschitz continuous on the compact domain $\mathcal{Z}\times\mathcal{X}$. Specifically, there exists an almost surely finite random constant $L>0$ such that $|f(\bz;\bx)-f(\bz';\bx')|\leq L\sqrt{\|\bz-\bz'\|_2^2+\|\bx-\bx'\|_2^2}$ for all $(\bz,\bx),(\bz',\bx')\in\mathcal{Z}\times\mathcal{X}$.
\end{assu}

Assumption~\ref{assu: gaussian} ensures that each simulation observation is conditionally unbiased for $f(\bz;\bx)$, given $f$, the sampled contexts, and the preceding sampling history. Although the constant-variance assumption may appear restrictive, it is often achievable in practice: by allocating the simulation budget across different $(\bz,\bx)$ pairs in proportion to their noise variances, one can effectively normalize the noise variance across decision--context pairs.

Assumption~\ref{assu: bounded_gradient} ensures that nearby decision--context pairs have similar objective values. On the compact domain, $f$ is therefore almost surely continuous and bounded. Together with the regularity of the surrogate, this condition allows us to control the approximation error over the continuous decision space through its values on a finite grid.

\section{Divide-and-Conquer SK-Based CSO}
\label{sec: sk_cso}
\label{sec: parallel_sk_cso}

Divide-and-conquer provides a general framework for reducing the computational
cost of fitting models to large datasets. Its basic idea is to partition the data
into smaller subsets, fit a local model to each subset, and aggregate the resulting
models. Smaller local fits reduce computation, but learning from fewer observations
may compromise the accuracy of the aggregated surrogate. We therefore develop a
new divide-and-conquer SK estimator designed to retain these computational savings
while preserving the convergence-rate guarantee of the full-data estimator,
obtained by fitting a single SK model to the entire simulation dataset.

\subsection{A Divide-and-Conquer SK Estimator}\label{subsection: DC}
We suppose that simulation data are generated under a total budget $n$. We implement
divide-and-conquer by allocating this budget equally across $m>1$ processors, each
generating a local dataset of $n/m$ observations and fitting an SK model to it. The
resulting local datasets are denoted by $\mathcal{D}_{n,1},\dots,\mathcal{D}_{n,m}$.
With standard dense-matrix factorization, the model-construction cost is
$\mathcal{O}((n/m)^3)$ per processor and
$\mathcal{O}(n^3/m^2)$ in total, compared with $\mathcal{O}(n^3)$ for the standard
framework. When the local models are fitted in parallel, the model-fitting time is
governed by the per-processor cost, apart from communication and synchronization overhead.
This reduction makes the framework computationally scalable as the simulation budget
grows.

Although the divide-and-conquer paradigm is conceptually straightforward, the central
challenge is to combine the $m$ local SK models while retaining the statistical
performance of the full-data estimator. We address this challenge by adapting each
local SK fit to the reduced sample size. Each processor uses the same kernel family but scales its
covariance from $k$ to $c_mk$, where $c_m\geq1$; all other modeling steps remain
unchanged. Let $\hat f_\ell$ denote the posterior mean fitted to $\mathcal D_{n,\ell}$.
The divide-and-conquer SK estimator is then defined as
\begin{equation}\label{eqn: dc_estimator}
    \bar{f}(\bz; \bx) = \frac{1}{m} \sum_{\ell=1}^{m} \hat{f}_\ell(\bz; \bx).
\end{equation}
This construction includes the full-data SK estimator as the special case $m=1$
and $c_m=1$.

Our key intuition is that parallelization introduces a statistical-computational tradeoff: increasing $m$ lowers the computational cost of each local fit but also reduces the sample size available to that fit. With less data, the prior mean may have a stronger influence on local estimates. The covariance scaling above reduces this influence when $c_m>1$: a larger working prior variance allows the local fit to depart further from the prior mean and rely more on the smaller local dataset. The scaling parameter $c_m$ should therefore be chosen to account for the local sample size $n/m$, which decreases as $m$ increases.
The formal analysis of how $c_m$ affects the estimator's statistical properties is
deferred to Section~\ref{sec: sample_efficiency_insights}.

Besides, it is worth noting that this covariance adjustment requires only a minimal change
to the standard SK formulation in Equation \eqref{eqn:SK_mu_sigma}.
Scaling changes the matrix entries while preserving its
size, so for a given $c_m$ each processor still factorizes an $(n/m)\times(n/m)$
matrix at a cost of $\mathcal O((n/m)^3)$. The same SK form also connects the local
fits to the full-data analysis. In the local posterior mean, scaling $k$ by $c_m$
is equivalent to using $k$ with an effective noise variance of $\sigma^2/c_m$.
The full-data posterior variance bounds, adapted to these auxiliary local models,
provide a starting point for the analysis of the aggregated estimator in Equation \eqref{eqn: dc_estimator}.

\subsection{Algorithm Design}
\label{subsection: adaption}
To implement the divide-and-conquer estimator in \eqref{eqn: dc_estimator} for
high-dimensional CSO, we specify how to generate simulation data on each processor
and choose the base kernel $k$ for its local covariance $c_mk$. As noted in
Section~\ref{sec: intro}, context and decision variables play distinct roles in
CSO. We account for this distinction in both the sampling design and the choice of
kernel.

First, the covariance function $k$, also known as the kernel function, measures the
similarity between the values of $f$ at different inputs. Unlike traditional problems, the
inputs in CSO consist of both decision and context variables, each of which may influence
the objective function $f$ in different ways. To reflect this structure, we adopt a
product kernel that is flexible to model similarities in the decision and context spaces
separately. Specifically, the kernel is defined as:
\[
k((\bz,\bx),(\bz',\bx')) := k_{\bz}(\bz,\bz')\,k_{\bx}(\bx,\bx'),
\]
where \(k_{\bz}\) and \(k_{\bx}\) are kernels on \(\mathcal{Z}\) and \(\mathcal{X}\). We
normalize both component kernels to have unit marginal variance, so that
$k_\bz(\bz,\bz)=k_\bx(\bx,\bx)=1$ and hence $k((\bz,\bx),(\bz,\bx))=1$. Then we may use
isotropic Mat\'ern kernels for both components, a common choice in SK for their flexible
control of smoothness. The smoothness parameter \(v>1\) governs sample-path
differentiability; for example, \(v=5/2\) yields twice-differentiable sample paths.

Second, we separate the sampling schemes in the context and decision spaces.
Each processor has a simulation budget of $n/m=n_{\bx}n_{\bz}$, where $n_{\bx}$
and $n_{\bz}$ denote the numbers of context and decision samples, respectively.
In the context space, each processor $\ell$ draws $n_{\bx}$ independent observations
from an exogenous distribution $\mathrm P$ on $\mathcal X$ describing variation
in operating conditions, such as demand distribution parameters across products,
as illustrated by the inventory application developed in
Section~\ref{sec: inventory_application}. For the convergence analysis, we
assume that $\mathrm P$ has a density $p$ bounded above and bounded away from
zero on $\mathcal X$. In the decision space, the processor selects $n_{\bz}$
design points in $\mathcal Z$ before observing simulation responses, with a
regular grid as one possible design. Simulating every pair in the Cartesian product of the
decision points and context samples generates the local dataset
$\mathcal D_{n,\ell}$, and accordingly the entire dataset $\mathcal D_n$ is the union of the local datasets.

\begin{algorithm}[!b]
\caption{Divide-and-Conquer SK-Based CSO Algorithm}
\label{alg:sk_cso_parallel}
\vspace{3pt}
\begin{algorithmic}[1]
    \Require Exogenous context distribution $\mathrm P$, total simulation budget $n$, covariance kernel $k$, and noise variance $\sigma^2$
    \State Choose the number of processors $m$, scaling parameter $c_m\geq1$, and local sample sizes $n_{\bx},n_{\bz}$ such that $mn_{\bx} n_{\bz}=n$.
    \For{$\ell = 1$ \textbf{to} $m$ \textbf{in parallel}}
        \State Draw $n_{\bx}$ independent contexts from $\mathrm P$, independently of the response surface and simulation noises.
        \State Select $n_{\bz}$ decision points before observing simulation responses (e.g., a regular grid).
        \State Simulate every pair of sampled decisions and contexts, using fresh independent simulation noises, to form $\mathcal D_{n,\ell}$.
        \State Fit the local SK model to $\mathcal D_{n,\ell}$ using \eqref{eqn:SK_mu_sigma} with covariance $c_mk$ and noise variance $\sigma^2$; denote its posterior mean by $\hat f_\ell$.
    \EndFor
    \State\Return $\bar f(\bz;\bx)=m^{-1}\sum_{\ell=1}^m\hat f_\ell(\bz;\bx)$.
\end{algorithmic}
\end{algorithm}

Algorithm~\ref{alg:sk_cso_parallel} outlines the steps for constructing the
divide-and-conquer estimator in \eqref{eqn: dc_estimator} using the product kernel
and local sampling design described above. In this algorithm,
we assume that the number of processors $m$, the covariance scaling parameter
$c_m$, and the local sample sizes $(n_{\bx},n_{\bz})$ are given. Their effects on
sample efficiency are deferred to Section~\ref{sec: sample_efficiency_insights}.

Algorithm~\ref{alg:sk_cso_parallel} uses a static design, with all decision points chosen before simulation. Each processor can therefore collect its data and fit its SK model once. Another option is sequential sampling, which uses the current fit to choose later decision points, potentially improving decision quality for a given simulation budget. However, each new point requires refitting the SK model on
a larger dataset, so the cumulative fitting cost can be substantial. To balance the decision quality and computational complexity, we propose a hybrid algorithm that starts with a regular grid and reserves part of the budget for sequential refinement. \ref{app:hybrid_sampling} presents the hybrid algorithms
and evaluates how the budget split affects decision quality and runtime.

\subsection{Measuring Decision Quality}\label{subsec: decision_quality}
To evaluate the estimator developed above, we examine the quality of the decisions it
produces. Let $\hat{\bz}^*(\bx)$ minimize the divide-and-conquer surrogate $\bar{f}(\cdot;\bx)$ over $\mathcal Z$. Its optimality gap at context $\bx$ is
$f(\hat{\bz}^*(\bx);\bx)-f(\bz^*(\bx);\bx)$. Because $\hat{\bz}^*(\bx)$ is not fixed but
depends on the context $\bx$ which can vary within the context space $\mathcal{X}$
according to the context distribution $\mathrm{P}$, we must evaluate the model's
performance in expectation. Therefore, the expected optimality gap (E-OptGap) serves as a
natural criterion for evaluating surrogate model performance in CSO:
\begin{equation}
    \mbox{E-OptGap}(\bar{f}):=\mathrm{E}_{\mathbf{X}}[f(\hat{\bz}^*(\mathbf{X});\mathbf{X})-f(\bz^*(\mathbf{X});\mathbf{X})].
\end{equation}
Here, $\mathbf X\sim\mathrm P$ is a new context independent of $f$ and the training data. The expectation holds $f$ and the fitted surrogate fixed, so E-OptGap remains random through the objective function and the training data under the model used below.

Sample efficiency is determined by the rate at which the E-OptGap converges to zero as $n\to\infty$, which characterizes the simulation budget needed to attain a target level of decision quality. Directly analyzing this rate is difficult because the recommended decision \(\hat{\bz}^*(\bx)\) depends on the estimated objective \(\bar{f}\). We therefore bound the E-OptGap by a uniform approximation error:
\begin{equation}\label{eqn: E-OptGap}
 \begin{aligned}
     \mbox{E-OptGap}(\bar{f})
     &\leq\ \mathrm{E}_{\mathbf{X}}[f(\hat{\bz}^*(\mathbf{X});\mathbf{X})-\bar{f}(\hat{\bz}^*(\mathbf{X});\mathbf{X})+\bar{f}(\bz^*(\mathbf{X});\mathbf{X})-f(\bz^*(\mathbf{X});\mathbf{X})]\\
     &\leq\  2\, \mathrm{E}_{\mathbf{X}}\,\big[\sup_{\bz}\big|f(\bz;\mathbf{X})-\bar{f}(\bz;\mathbf{X})\big|\big]\\
     &=\  2\, \mathrm{E}_{\mathbf{X}}\|f(\cdot;\mathbf{X})-\bar{f}(\cdot;\mathbf{X})\|_{\mathcal{L}_\infty}.
 \end{aligned}
\end{equation}
The first inequality holds because $\hat{\bz}^*(\bx)$ is defined to minimize the surrogate model $\bar{f}(\cdot;\bx)$, ensuring $-\bar{f}(\hat{\bz}^*(\bx);\bx) +\bar{f}(\bz^*(\bx);\bx) \geq 0$ for any context $\bx$.  The second inequality bounds these pointwise differences using the supremum of the absolute error across the decision space.

The error bound above reveals exactly why analyzing sample efficiency in CSO is theoretically challenging. As the bound demonstrates, the E-OptGap is governed by the SK estimator's maximum approximation error across all decisions, averaged over the stochastic context. This again confirms the key departure from traditional applications of SK, which typically focus on minimizing average estimation error under the $\mathcal{L}_2$-norm. Consequently, analyzing the performance of an SK estimator in this CSO setting is inherently more challenging, as it requires bounding a composite error metric that nests an $\mathcal{L}_\infty$-norm within an expectation, rather than relying on standard $\mathcal{L}_2$-norm analysis. This necessitates the development of a tailored theoretical framework to effectively bound and analyze sample efficiency.

\section{Sample Efficiency and Insights for Parallelization}
\label{sec: sample_efficiency_insights}

Using the E-OptGap defined in Section~\ref{subsec: decision_quality}, we now examine the sample efficiency of the divide-and-conquer estimator in Algorithm~\ref{alg:sk_cso_parallel}. We first establish a full-data benchmark by deriving a convergence-rate bound for a single SK estimator. We then derive the corresponding bound for the divide-and-conquer estimator under the same simulation budget. Comparing the two bounds yields design insights into when the divide-and-conquer estimator can match the order of the full-data E-OptGap bound.

\subsection{Full-Data Sample Efficiency}
\label{subsec: sample_efficiency}
\label{subsection: allocation}

For the full-data benchmark, we set $m=c_m=1$ in Algorithm~\ref{alg:sk_cso_parallel} and denote the resulting SK estimator by $\hat{f}$. We fit $\hat{f}$ to the dataset $\mathcal D_n$, obtained by simulating every pair in $\mathcal Z_n\times\mathcal X_n$. Here $\mathcal X_n$ contains $n_{\bx}^{\mathrm{full}}$ sampled contexts and $\mathcal Z_n$ contains $n_{\bz}^{\mathrm{full}}$ sampled decision points, giving $n=n_{\bx}^{\mathrm{full}}n_{\bz}^{\mathrm{full}}$ observations in total.

For the convergence analysis, we assume that the unknown function $f\sim\mathrm{GP}(0,k)$, where $k$ is the normalized product Mat\'ern kernel specified in Section~\ref{subsection: adaption}. The full-data SK estimator uses this same kernel. The training contexts are drawn from the distribution $\mathrm P$ specified in Section~\ref{subsection: adaption}, independently of $f$ and the simulation noises. The dimensions $d_\bz$ and $d_\bx$, kernels $k_\bz$ and $k_\bx$, and noise variance $\sigma^2>0$ are fixed as the simulation budget $n=n_{\bx}^{\mathrm{full}} n_{\bz}^{\mathrm{full}}$ grows.
The stochastic bounds below are with respect to this joint law.

Notice that Equation~\eqref{eqn: E-OptGap} reduces the analysis to bounding the largest prediction error over decisions at each context and then averaging over contexts. We use a finite grid $\mathcal Z^D$ to bound that maximum. This grid is used for the analysis and can be finer than the sampled decision set $\mathcal Z_n$. Lemma~\ref{lem: discrete} quantifies the error from this discretization. Its proof is given in \ref{proof: lemma_discrete}.

\begin{lemma}\label{lem: discrete}
Suppose that Assumptions \ref{assu: gaussian} and \ref{assu: bounded_gradient} hold. Let $\mathcal{Z}^D$ denote a grid discretization of the decision space $\mathcal{Z}$, with size $N=|\mathcal{Z}^D|$ and fill distance $\tau_N$. There exists $L_n=\mathcal{O}_{\mathbb P_0}(n\sigma^{-2})$ such that, for every $\bx\in\mathcal X$,
\begin{equation*}
\|f(\cdot;\bx)-\hat{f}(\cdot;\bx)\|_{\mathcal{L}_\infty}\leq\sup_{\bz\in{\mathcal{Z}^D}} |f(\bz;\bx)-\hat{f}(\bz;\bx)| +L_n \tau_N.
\end{equation*}
\end{lemma}

A sufficiently fine grid makes the discretization term $L_n\tau_N$ negligible. Conditional on the training data, the prediction errors on the grid are centered Gaussian. A Gaussian maximum bound therefore controls their maximum using the largest posterior standard deviation. Lemma~\ref{lem: sup_bound_z} bounds this quantity by separating the effects of decision and context sampling. Its proof is given in \ref{proof: sup_bound_z}.

\begin{lemma}\label{lem: sup_bound_z}
Suppose that Assumptions \ref{assu: gaussian} and \ref{assu: bounded_gradient} hold. Let $\tau_\bz$ be the fill distance of the sampled decision set $\mathcal Z_n$, and define
\[
\sigma_{n_{\bx}^{\mathrm{full}}}^2(\bx)
=1-\bk_X(\bx)^\top (K_{XX}+\sigma^2\mathbf I)^{-1}\bk_X(\bx),
\]
where $\bk_X(\bx)=(k_\bx(\bx,\bx_1),k_\bx(\bx,\bx_2),\dots,k_\bx(\bx,\bx_{n_{\bx}^{\mathrm{full}}}))^\top$ and $K_{XX}$ is an $n_{\bx}^{\mathrm{full}}\times n_{\bx}^{\mathrm{full}}$ matrix with $(i,j)$-th entry given by $k_\bx(\bx_i,\bx_j)$.
There exists a constant $C_v>0$, depending only on the domains and the Mat\'ern kernel parameters, such that, for every context $\bx\in\mathcal X$,
\begin{equation*}
\sup_{\bz\in\mathcal Z}\sigma_n(\bz,\bx)\leq C_v\left[\tau_\bz^v+\sigma_{n_{\bx}^{\mathrm{full}}}(\bx)\right].
\end{equation*}
\end{lemma}

Decision sampling enters through the fill distance of $\mathcal Z_n$. Context sampling enters through the posterior standard deviation for a fixed sampled decision, which is the same at every sampled decision because the Cartesian design uses the same contexts throughout. This separation allows us to relate each part of the bound to its own sample size. Averaging the context term over $\mathrm P$ and applying Lemma~\ref{lem: discrete} and the Gaussian maximum bound gives Proposition~\ref{prop: sup_bound}. The proof is provided in \ref{proof: thm_sup_bound}.

\begin{prop}\label{prop: sup_bound}
Suppose that Assumptions~\ref{assu: gaussian}
and~\ref{assu: bounded_gradient} hold. Let $\tau_\bz$ denote the fill
distance of the sampled decision set
$\mathcal{Z}_n=\{\bz_1,\bz_2,\dots,\bz_{n_{\bz}^{\mathrm{full}}}\}$. As
$n_{\bx}^{\mathrm{full}},n_{\bz}^{\mathrm{full}}\to\infty$ with $n=n_{\bx}^{\mathrm{full}} n_{\bz}^{\mathrm{full}}$, we have
\begin{equation}\label{eqn: E-optgap_general}
\mbox{E-OptGap}(\hat{f})\ = \mathcal{O}_{\mathbb P_0}\left(\left(\bigl(n_{\bx}^{\mathrm{full}}\bigr)^{-\frac{v}{2v+d_\bx}}+ \tau_\bz^v\right)\sqrt{\log n} \right).
\end{equation}
where $\mathbb P_0$ is the joint probability law of the GP objective function $f$, the sampled training contexts, and the simulation noises.
\end{prop}

Proposition~\ref{prop: sup_bound} shows how the sample allocation and decision design affect the E-OptGap bound. For a regular decision grid, $\tau_\bz=\mathcal O(\bigl(n_{\bz}^{\mathrm{full}}\bigr)^{-1/d_\bz})$. Substituting this relation into the bound and balancing the two terms subject to $n_{\bx}^{\mathrm{full}} n_{\bz}^{\mathrm{full}}=n$ gives the following allocation and convergence-rate guarantee. The proof is given in \ref{proof: thm_sup_bound_grid}.

\begin{thm}\label{cor: sup_bound_grid}
Suppose that Assumptions~\ref{assu: gaussian}
and~\ref{assu: bounded_gradient} hold. Assume that Algorithm~\ref{alg:sk_cso_parallel} is run with $m=1$, $c_m=1$, and a regular grid in the decision space.
If the sample size allocations are chosen as
\begin{equation}\label{eqn: allocation}
 n_{\bx}^{\mathrm{full}}\asymp n^{\frac{2v+d_\bx}{2v+d_\bx+d_\bz}},\quad \mbox{and}\quad n_{\bz}^{\mathrm{full}}\asymp n^{\frac{d_\bz}{2v+d_\bx+d_\bz}}
\end{equation}
with $n_{\bx}^{\mathrm{full}} n_{\bz}^{\mathrm{full}}=n$, then the resulting E-OptGap satisfies
\begin{equation*}
\text{E-OptGap}(\hat{f}) = \mathcal{O}_{\mathbb P_0}\left(n^{-\frac{v}{2v+d_\bx+d_\bz}}\sqrt{\log n}\right).
\end{equation*}
\end{thm}

The context and decision dimensions play different roles in the allocation rule, but enter the polynomial decay exponent through their sum, $d_\bx+d_\bz$. Thus, increasing either dimension slows the guaranteed improvement in decision quality as the budget grows, whereas greater kernel smoothness improves the guaranteed rate. For fixed dimensions, the decay exponent approaches $1/2$ as $v$ increases. We use this E-OptGap bound as the full-data benchmark. In the parallel design, we keep the total simulation budget fixed and allow the allocation between context and decision samples to change.

\subsection{Sample Efficiency of the Divide-and-Conquer Estimator}
\label{subsec: aggregate_decision_quality}

Following an approach similar to the analysis of Proposition~\ref{prop: sup_bound},
we obtain the following E-OptGap bound for the divide-and-conquer estimator.
Each processor uses a fixed regular grid in the decision space.
The proof is provided in \ref{proof: aggregate_fixed_parameters}.

\begin{prop}\label{prop: aggregate_fixed_parameters}
Suppose that Assumptions~\ref{assu: gaussian}
and~\ref{assu: bounded_gradient} hold. Assume additionally that each processor in Algorithm~\ref{alg:sk_cso_parallel} uses a regular grid in the decision space.
If $c_m n_{\bx}\to\infty$, then we have
\begin{equation*}
\thinmuskip=1.8mu \medmuskip=2mu \thickmuskip=3mu
\mathrm{E\text{-}OptGap}(\bar f)
=\mathcal O_{\mathbb P_0}\!\left(
\sqrt{\max\!\left\{1,\frac{c_m}{m}\right\}}
\left[
(c_mn_{\bx})^{-\frac{v}{2v+d_\bx}}
+\left(\frac{\log(2n_{\bx})}{n_{\bx}}\right)^{\frac{v}{d_\bx}}
+(n_{\bz})^{-v/d_\bz}
\right]\sqrt{\log(c_mn/m)}
\right).
\end{equation*}
\end{prop}

Proposition~\ref{prop: sup_bound} bounds E-OptGap for the full-data estimator in
terms of sampling in the context and decision spaces.
Proposition~\ref{prop: aggregate_fixed_parameters} gives the corresponding
result for the divide-and-conquer estimator. The first and third terms
inside the brackets correspond to the terms for context- and decision-space
sampling in Proposition~\ref{prop: sup_bound}, respectively. The second is an
additional term arising from the finite context sample available to each
processor. When $c_m=1$, the second term
decays faster than the first and therefore does not
affect the leading order of the bound. If $m=1$ as well, then
$\bar f=\hat f$ is the full-data estimator, so
Proposition~\ref{prop: aggregate_fixed_parameters} recovers the bound in
Proposition~\ref{prop: sup_bound} using the same allocation of the simulation budget.

The bound in Proposition~\ref{prop: aggregate_fixed_parameters} depends on
how the local budget $n/m$ is allocated between contexts and decisions.
For given $m$ and $c_m$, Proposition~\ref{prop: sup_bound_grid_parallel}
specifies an allocation that attains the best asymptotic order of this
bound under the stated growth condition and gives the corresponding
E-OptGap rate. {The growth condition in \eqref{eqn: parallel_growth_condition}
ensures that each local model has enough context samples to keep the
additional context-sampling error asymptotically negligible.}
The proof is provided in
\ref{proof: prop_sup_bound_grid_parallel}.

\begin{prop}\label{prop: sup_bound_grid_parallel}
Suppose that the conditions of
Proposition~\ref{prop: aggregate_fixed_parameters} hold.
Choose the local sample size allocations as
\begin{equation}\label{eqn: allocation_parallel}
n_{\bx}\asymp \left(\frac{n}{m}\right)^{\frac{2v+d_\bx}{2v+d_\bx+d_\bz}}c_m^{-\frac{d_\bz}{2v+d_\bx+d_\bz}},
\qquad
n_{\bz}\asymp \left(\frac{n}{m}\right)^{\frac{d_\bz}{2v+d_\bx+d_\bz}}c_m^{\frac{d_\bz}{2v+d_\bx+d_\bz}}
\end{equation}
with $mn_{\bx} n_{\bz}=n$.
If $c_m$ and $m$ satisfy the growth conditions $n/m\to\infty$ and
\begin{equation}\label{eqn: parallel_growth_condition}
c_m\left(\frac{nc_m}{m}\right)^{-\frac{2v}{2v+d_\bx+d_\bz}}
\log\!\left(\frac{nc_m}{m}\right) \to 0,
\end{equation}
then
\begin{equation}\label{eqn: aggregate_coordinated_rate}
\mathrm{E\text{-}OptGap}(\bar f)
=\mathcal O_{\mathbb P_0}\!\left(
\sqrt{\max\!\left\{1,\frac{c_m}{m}\right\}}
\left(\frac{nc_m}{m}\right)^{-\frac{v}{2v+d_\bx+d_\bz}}
\sqrt{\log\left(\frac{nc_m}{m}\right)}
\right).
\end{equation}
\end{prop}

\subsection{Preserving Full-Data Sample Efficiency under Parallelization}
\label{subsec: preserving_efficiency}

Parallelization creates a statistical tradeoff: smaller local fits reduce computation but leave each local model with less information. Proposition~\ref{prop: sup_bound_grid_parallel} shows how sample efficiency depends on the number of processors, covariance scaling, and sample allocation. The following theorem coordinates these choices to retain the full-data convergence-rate bound in Theorem~\ref{cor: sup_bound_grid}. The proof is provided in \ref{proof: preserve_full_rate}.

\begin{thm}\label{thm: preserve_full_rate}
Suppose that Assumptions~\ref{assu: gaussian}
and~\ref{assu: bounded_gradient} hold. Assume additionally that each processor in Algorithm~\ref{alg:sk_cso_parallel} uses a regular grid in the decision space. Set $c_m\asymp m$ and choose the
local sample size allocations as
\begin{equation*}
n_{\bx}\asymp \frac{1}{m} n^{\frac{2v+d_\bx}{2v+d_\bx+d_\bz}},
\qquad
n_{\bz}\asymp n^{\frac{d_\bz}{2v+d_\bx+d_\bz}}
\end{equation*}
with $mn_{\bx} n_{\bz}=n$.
If
$m=o\!\left(n^{\frac{2v}{2v+d_\bx+d_\bz}}/\log n\right)$,
then the resulting E-OptGap satisfies
\begin{equation}\label{eq: preserved_rate}
\mathrm{E\text{-}OptGap}(\bar f)
=\mathcal O_{\mathbb P_0}\!\left(
n^{-\frac{v}{2v+d_\bx+d_\bz}}\sqrt{\log n}
\right).
\end{equation}
\end{thm}

The theorem links covariance scaling to the number of processors, limits parallel growth relative to the simulation budget, and specifies how the local allocation differs from the full-data design. We examine these implications in turn.

\subsubsection{Covariance Scaling Must Keep Pace with Parallelization.}

The covariance scaling provides an effective mechanism for offsetting
the convergence-rate loss induced by partitioning. Without covariance
adjustment ($c_m=1$), Proposition~\ref{prop: sup_bound_grid_parallel} gives
\begin{equation*}
\mathrm{E\text{-}OptGap}(\bar f)
=\mathcal O_{\mathbb P_0}\!\left(
\left(\frac{n}{m}\right)^{-\frac{v}{2v+d_\bx+d_\bz}}
\left[\log\left(\frac{n}{m}\right)\right]^{1/2}
\right),\qquad n/m\to\infty.
\end{equation*}
Compared with the full-data benchmark in
Theorem~\ref{cor: sup_bound_grid}, its polynomial term has an additional
multiplier $m^{v/(2v+d_\bx+d_\bz)}$. As $m$ grows with $n$, this multiplier
increases, indicating a slower convergence-rate guarantee. With covariance
scaling, the multiplier comparing the polynomial term in
\eqref{eqn: aggregate_coordinated_rate} with the full-data term
$n^{-v/(2v+d_\bx+d_\bz)}$ becomes
\begin{equation}\label{eq: rate_decomposition}
\sqrt{\max\!\left\{1,\frac{c_m}{m}\right\}}
\left(\frac{m}{c_m}\right)^{\frac{v}{2v+d_\bx+d_\bz}}
=\begin{cases}
\displaystyle \left(\frac{m}{c_m}\right)^{\frac{v}{2v+d_\bx+d_\bz}},
& 1\leq c_m\leq m,\\[6pt]
\displaystyle \left(\frac{c_m}{m}\right)^{\frac12-\frac{v}{2v+d_\bx+d_\bz}},
& c_m>m.
\end{cases}
\end{equation}
Equation~\eqref{eq: rate_decomposition} shows that this multiplier diverges
when either $c_m/m\to0$ or $c_m/m\to\infty$. Thus, within the bound in
Proposition~\ref{prop: sup_bound_grid_parallel}, $c_m\asymp m$ is the only
order that keeps the multiplier bounded. In this case,
$nc_m/m\asymp n$, so both the polynomial and logarithmic terms retain their
full-data orders. This same-order condition has a simple interpretation. A local fit uses $n/m$
rather than $n$ observations, so the noise term in its normalized SK posterior
mean is $m$ times as large as in the full-data fit. Covariance scaling offsets
this increase by a factor $c_m$: in the local SK posterior mean, multiplying
the working covariance by $c_m$ is algebraically equivalent to replacing
$\sigma^2$ with $\sigma^2/c_m$. Matching the local and full-data orders
therefore requires $c_m\asymp m$.

\subsubsection{Parallel Scale Must Match the Simulation Budget.}

Even with $c_m=m$, Proposition~\ref{prop: sup_bound_grid_parallel} yields the
full-data convergence rate under the condition
\begin{equation}\label{eq: parallel_budget_condition}
m=o\!\left(n^{\frac{2v}{2v+d_\bx+d_\bz}}/\log n\right).
\end{equation}
This follows by substituting $nc_m/m=n$ into
\eqref{eqn: parallel_growth_condition}; the resulting restriction also
ensures the simulation budget received by each processor satisfies $n/m\to\infty$.

Condition~\eqref{eq: parallel_budget_condition} ties the parallel scale $m$
supported by the full-data rate guarantee to the data available at each
processor. Increasing $m$ divides the computational workload, but it also
divides the local simulation budget. Covariance scaling through $c_m$ changes how each local model uses its $n/m$ observations without increasing the local sample size. Even maintaining
a fixed simulation budget per processor is insufficient for this
guarantee: the local budget must itself grow. Dimensionality further
restricts the expansion of parallelization. If $m\asymp n^\kappa$, the
sufficient condition holds for
$0<\kappa<2v/(2v+d_\bx+d_\bz)$, so higher dimensions narrow the range of
parallel growth covered by the guarantee. Each local fit must still
learn across contexts and cover the decision space, and both sampling
tasks become more demanding as their respective dimensions increase.
Higher dimensions therefore both slow the guaranteed convergence rate and reduce
the scope for distributing computation while retaining the full-data
rate guarantee, as reflected in Equations~\eqref{eqn: aggregate_coordinated_rate} and~\eqref{eq: parallel_budget_condition}, respectively.

\subsubsection{Parallelization Divides Context Samples, Not Decision Samples.}

For $c_m\asymp m$, the context and decision sample sizes on each processor
follow from \eqref{eqn: allocation_parallel}. Compared with the full-data
sample sizes $(n_{\bx}^{\mathrm{full}},n_{\bz}^{\mathrm{full}})$ in Theorem~\ref{cor: sup_bound_grid}, they can
be expressed as
\begin{equation}\label{eq: full_rate_allocation}
n_{\bx}\asymp\frac{n_{\bx}^{\mathrm{full}}}{m},\qquad n_{\bz}\asymp n_{\bz}^{\mathrm{full}}.
\end{equation}
The number of decision points per processor thus remains of the same order
as in the full-data design, while the number of contexts per processor
decreases by a factor of order $m$.

The reason for this allocation lies in how the two sample sizes enter the
bound in Proposition~\ref{prop: aggregate_fixed_parameters}. The leading
context term depends on $c_m n_{\bx}$, so choosing $c_m\asymp m$ compensates
for the reduction in the local context sample size by a factor of order $m$.
The decision term, $(n_{\bz})^{-v/d_\bz}$, depends directly on the number of
decision points per processor. Reducing that number below the order of
$n_{\bz}^{\mathrm{full}}$ would worsen the order of this term. The allocation
therefore preserves decision-space coverage at the order needed to match
the full-data bound.

\section{Numerical Study}\label{sec: numerical_study}

This section presents two sets of numerical experiments. The first in Section~\ref{sec:test-functions} evaluates the proposed SK-based CSO approach on a test function in high dimensions, with particular attention to solution quality and computational cost. The second in Section~\ref{sec:inventory-applications} examines its performance in multi-echelon inventory systems and benchmarks it against methods used in industry practice and established algorithms from the literature.

\subsection{Experiments on the Test Function}
\label{sec:test-functions}
We use a modified Griewank response to evaluate our algorithms because it provides a scalable benchmark with a known contextual optimum. The function is defined as
\begin{equation*}
    f(\mathbf z; \mathbf x)=50\left[1+
    \frac{\|\mathbf z\|^2+\|\mathbf x\|^2}{4000}
    -\prod_{i=1}^{d_{\mathbf z}}\cos\!\left(\frac{z_i}{\sqrt{20}}\right)
    \prod_{j=1}^{d_{\mathbf x}}\cos\!\left(\frac{x_j}{\sqrt{20}}\right)\right],
\end{equation*}
where $\mathbf z\in[-4,4]^{d_{\mathbf z}}$ denotes the decision variables and $\mathbf x\in[-4,4]^{d_{\mathbf x}}$ the observed context.
Each simulation observation equals $f(\mathbf z;\mathbf x)+\epsilon$, where the observation error is conditionally Gaussian with mean zero and variance $f(\mathbf z;\mathbf x)$.

We use Algorithm~\ref{alg:sk_cso_parallel} with $m=1$ and $c_m=1$ for the dimension and smoothness experiments, and with multiple processors for the parallel experiments.   The numbers of decision and context sample points are chosen under the guidance of Equations~\eqref{eqn: allocation} and~\eqref{eqn: allocation_parallel} for the nonparallel and parallel algorithms, respectively. Given a simulation budget $n$, we minimize the fitted surrogates using the L-BFGS-B implementation in SciPy~\citep{virtanen2020scipy}.
For each test context $\mathbf x_j$, we minimize the approximation to obtain a decision $\widehat{\mathbf z}(\mathbf x_j)$ and evaluate it using the true objective function. Let $f^*(\bx)$ denote the optimal objective
value at context $\bx$. The relative gap averages $[f(\widehat{\mathbf z}(\mathbf x_j);\mathbf x_j)-f^*(\mathbf x_j)]/f^*(\mathbf x_j)$ over all test contexts and is reported in percent. The dimension and smoothness experiments use 60 macro-replications and 500 common test contexts; the parallel experiments use 30 macro-replications and 100 common test contexts. Reported uncertainty is the mean $\pm1.96$ standard errors across macro-replications, conditional on the common contexts and reported parameter configurations.

\subsubsection{Effects of decision and context dimensions.}

\begin{figure}[!b]
    \centering
    \includegraphics[width=\textwidth]{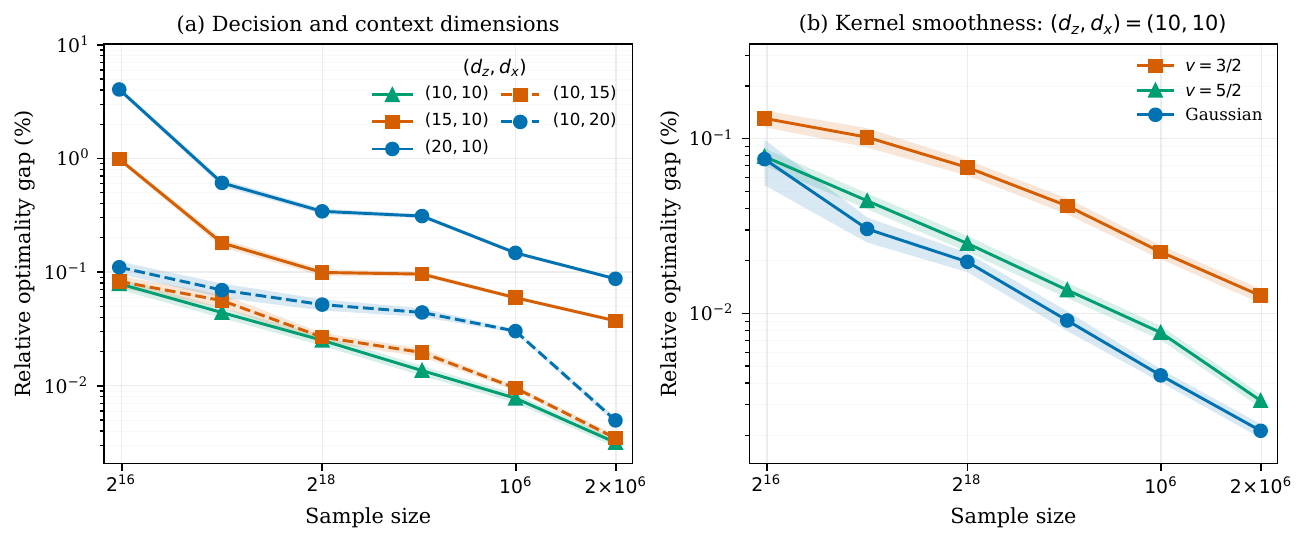}
    \caption{Relative optimality gaps for the modified Griewank response with varied dimensions and kernel smoothness.}
    \label{fig:dimension-smoothness}
\end{figure}

We vary $d_{\mathbf z}\in\{10,15,20\}$ with $d_{\mathbf x}=10$, and $d_{\mathbf x}\in\{10,15,20\}$ with $d_{\mathbf z}=10$, separately. We use Algorithm~\ref{alg:sk_cso_parallel} with $m=1$ and $c_m=1$, a static Cartesian design, and a product Mat\'ern kernel with smoothness $v=5/2$ in both spaces. Target budgets are $n\in\{2^{16},2^{17},2^{18},2^{19},1\times10^6,2\times10^6\}$, and optimization uses five starts per context. Figure~\ref{fig:dimension-smoothness}(a) reports the results.

Figure~\ref{fig:dimension-smoothness}(a) shows three patterns. First, increasing the simulation budget reduces the mean relative optimality gap in all five settings. Second, a higher decision dimension leads to larger gaps at every reported budget. At $n=2\times10^6$, increasing $d_{\mathbf z}$ from 10 to 15 and 20 with $d_{\mathbf x}=10$ raises the mean relative gap from below $0.01\%$ to $0.04\%$ and $0.09\%$, respectively. Third, context dimension has a weaker but generally adverse effect in these experiments. With $d_{\mathbf z}=10$, the mean relative gaps at the largest budget remain below $0.01\%$ for context dimensions 10, 15, and 20, although the mean gap increases with context dimension at most tested budgets. These results suggest that simulation budgets should reflect the complexity of the decision space as well as total input dimension. Expanding the set of controllable decisions may need additional simulation resources to maintain accuracy, whereas incorporating more contextual variables imposes a smaller accuracy penalty.

\subsubsection{Effects of kernel smoothness.}

To examine the role of kernel smoothness, we compare product Mat\'ern kernels with $v=3/2$ and $v=5/2$ and the Gaussian kernel ($v=\infty$), using $d_{\mathbf z}=d_{\mathbf x}=10$.

Figure~\ref{fig:dimension-smoothness}(b) reports relative optimality gaps against realized sample counts. It shows that mean relative gaps decrease with the budget for all three kernels. The Gaussian kernel achieves the smallest means, followed by Mat\'ern-$5/2$ and Mat\'ern-$3/2$, although the Gaussian advantage over Mat\'ern-$5/2$ is not statistically clear at the smallest budget. This ordering is consistent with the Griewank response being infinitely differentiable: smoother kernels impose regularity assumptions that better match this response and can improve learning near the optimum. The comparison therefore suggests that kernel choice can affect the simulation effort needed for accurate decisions.

\subsubsection{Performance of parallel SK-based CSO algorithm.}
We evaluate Algorithm~\ref{alg:sk_cso_parallel}, comparing decision accuracy and computational cost across simulation budgets and the number of processors. We use $d_{\mathbf z}=20$, $d_{\mathbf x}=10$, one observation per training point, five optimization starts per context, and $m\in\{1,2,4,8,16,32\}$ processors. Target budgets are $n\in\{2^{15},\ldots,2^{22}\}$. Table~\ref{tab:dc_tensor_gp_griewank_time} reports relative optimality gaps (\%) and computational times (seconds).

\begin{table}[!t]
    \centering
    \renewcommand{\arraystretch}{1.1}
    \setlength{\aboverulesep}{0.25ex}
    \setlength{\belowrulesep}{0.35ex}
    \caption{Relative optimality gap and computational time of the divide-and-conquer static SK-CSO algorithm on the modified Griewank response.}
    \label{tab:dc_tensor_gp_griewank_time}
    \vspace{2pt}
    \newsavebox{\staticResultsBox}
    \newlength{\staticResultsWidth}
    \sbox{\staticResultsBox}{%
        \begin{tabular}{ccrrrrrr}
            \toprule
            Metric & Budget $n$ & $m=1$ & $m=2$ & $m=4$ & $m=8$ & $m=16$ & $m=32$ \\
            \midrule
            \multirow{8}{*}{\shortstack{Relative\\Optimality Gap (\%)}}
            & $2^{15}$ & $10.84\pm1.86$ & $25.79\pm3.18$ & $44.43\pm0.61$ & $49.96\pm0.08$ & $50.05\pm0.00$ & $50.05\pm0.00$ \\
            & $2^{16}$ & $2.27\pm0.23$ & $4.46\pm0.43$ & $14.10\pm1.51$ & $40.51\pm1.27$ & $49.79\pm0.14$ & $50.05\pm0.00$ \\
            & $2^{17}$ & $0.66\pm0.08$ & $0.94\pm0.09$ & $1.95\pm0.21$ & $6.54\pm0.50$ & $26.11\pm2.52$ & $46.95\pm0.44$ \\
            & $2^{18}$ & $0.27\pm0.03$ & $0.35\pm0.04$ & $0.46\pm0.06$ & $1.09\pm0.12$ & $2.86\pm0.39$ & $8.99\pm1.04$ \\
            & $2^{19}$ & $0.18\pm0.01$ & $0.15\pm0.01$ & $0.15\pm0.02$ & $0.25\pm0.02$ & $0.48\pm0.06$ & $1.13\pm0.13$ \\
            & $2^{20}$ & $0.16\pm0.01$ & $0.09\pm0.01$ & $0.07\pm0.01$ & $0.07\pm0.01$ & $0.10\pm0.01$ & $0.20\pm0.02$ \\
            & $2^{21}$ & $0.14\pm0.01$ & $0.08\pm0.00$ & $0.04\pm0.00$ & $0.03\pm0.00$ & $0.03\pm0.00$ & $0.05\pm0.00$ \\
            & $2^{22}$ & $0.14\pm0.01$ & $0.07\pm0.01$ & $0.04\pm0.00$ & $0.02\pm0.00$ & $0.02\pm0.00$ & $0.02\pm0.00$ \\
            \midrule
            \multirow{8}{*}{\shortstack{Total\\Runtime (s)}}
            & $2^{15}$ & $0.09\pm0.00$ & $0.06\pm0.01$ & $0.04\pm0.00$ & $0.11\pm0.03$ & $0.49\pm0.01$ & $0.77\pm0.01$ \\
            & $2^{16}$ & $0.25\pm0.01$ & $0.12\pm0.01$ & $0.07\pm0.01$ & $0.06\pm0.01$ & $0.11\pm0.01$ & $1.01\pm0.01$ \\
            & $2^{17}$ & $0.53\pm0.01$ & $0.24\pm0.01$ & $0.14\pm0.02$ & $0.09\pm0.01$ & $0.09\pm0.01$ & $0.16\pm0.01$ \\
            & $2^{18}$ & $1.58\pm0.04$ & $0.56\pm0.02$ & $0.28\pm0.02$ & $0.16\pm0.01$ & $0.13\pm0.01$ & $0.15\pm0.01$ \\
            & $2^{19}$ & $5.98\pm0.15$ & $1.52\pm0.03$ & $0.59\pm0.01$ & $0.32\pm0.03$ & $0.22\pm0.02$ & $0.21\pm0.01$ \\
            & $2^{20}$ & $20.06\pm0.38$ & $5.29\pm0.11$ & $1.66\pm0.04$ & $0.68\pm0.02$ & $0.42\pm0.02$ & $0.37\pm0.03$ \\
            & $2^{21}$ & $66.05\pm1.12$ & $18.75\pm0.37$ & $5.65\pm0.12$ & $1.78\pm0.02$ & $0.85\pm0.02$ & $0.65\pm0.02$ \\
            & $2^{22}$ & $194.15\pm3.43$ & $59.01\pm1.16$ & $19.08\pm0.31$ & $6.18\pm0.08$ & $2.14\pm0.03$ & $1.16\pm0.02$ \\
            \midrule
            \multirow{8}{*}{\shortstack{Fitting\\Time (s)}}
            & $2^{15}$ & $0.07\pm0.00$ & $0.04\pm0.01$ & $0.01\pm0.00$ & $0.01\pm0.00$ & $0.01\pm0.01$ & $0.00\pm0.00$ \\
            & $2^{16}$ & $0.23\pm0.01$ & $0.10\pm0.01$ & $0.04\pm0.01$ & $0.02\pm0.01$ & $0.01\pm0.00$ & $0.00\pm0.00$ \\
            & $2^{17}$ & $0.51\pm0.01$ & $0.21\pm0.01$ & $0.11\pm0.02$ & $0.04\pm0.01$ & $0.02\pm0.01$ & $0.01\pm0.00$ \\
            & $2^{18}$ & $1.56\pm0.04$ & $0.53\pm0.02$ & $0.23\pm0.02$ & $0.10\pm0.01$ & $0.05\pm0.01$ & $0.02\pm0.01$ \\
            & $2^{19}$ & $5.94\pm0.15$ & $1.47\pm0.03$ & $0.54\pm0.01$ & $0.25\pm0.03$ & $0.12\pm0.02$ & $0.05\pm0.01$ \\
            & $2^{20}$ & $20.01\pm0.38$ & $5.23\pm0.11$ & $1.58\pm0.04$ & $0.58\pm0.02$ & $0.28\pm0.02$ & $0.16\pm0.03$ \\
            & $2^{21}$ & $65.98\pm1.12$ & $18.66\pm0.37$ & $5.54\pm0.12$ & $1.64\pm0.02$ & $0.66\pm0.02$ & $0.36\pm0.02$ \\
            & $2^{22}$ & $194.03\pm3.43$ & $58.89\pm1.16$ & $18.93\pm0.31$ & $5.98\pm0.08$ & $1.87\pm0.03$ & $0.76\pm0.01$ \\
            \midrule
            \multirow{8}{*}{\shortstack{Optimization\\Time (s)}}
            & $2^{15}$ & $0.01\pm0.00$ & $0.02\pm0.00$ & $0.03\pm0.00$ & $0.10\pm0.03$ & $0.48\pm0.01$ & $0.76\pm0.01$ \\
            & $2^{16}$ & $0.02\pm0.00$ & $0.02\pm0.00$ & $0.03\pm0.00$ & $0.04\pm0.00$ & $0.11\pm0.01$ & $1.00\pm0.01$ \\
            & $2^{17}$ & $0.02\pm0.00$ & $0.02\pm0.00$ & $0.03\pm0.00$ & $0.05\pm0.00$ & $0.07\pm0.00$ & $0.15\pm0.01$ \\
            & $2^{18}$ & $0.02\pm0.00$ & $0.03\pm0.00$ & $0.04\pm0.00$ & $0.06\pm0.00$ & $0.08\pm0.00$ & $0.13\pm0.00$ \\
            & $2^{19}$ & $0.03\pm0.00$ & $0.04\pm0.00$ & $0.06\pm0.00$ & $0.07\pm0.00$ & $0.10\pm0.00$ & $0.16\pm0.00$ \\
            & $2^{20}$ & $0.05\pm0.00$ & $0.06\pm0.00$ & $0.08\pm0.00$ & $0.10\pm0.00$ & $0.14\pm0.00$ & $0.21\pm0.00$ \\
            & $2^{21}$ & $0.07\pm0.00$ & $0.09\pm0.00$ & $0.11\pm0.00$ & $0.14\pm0.00$ & $0.20\pm0.00$ & $0.29\pm0.00$ \\
            & $2^{22}$ & $0.11\pm0.01$ & $0.12\pm0.00$ & $0.15\pm0.01$ & $0.21\pm0.00$ & $0.27\pm0.00$ & $0.40\pm0.00$ \\
            \bottomrule
    \end{tabular}}
    \global\staticResultsWidth=\wd\staticResultsBox
    \resizebox{\textwidth}{!}{\usebox{\staticResultsBox}}
\end{table}
Table~\ref{tab:dc_tensor_gp_griewank_time} yields four findings. First, increasing $m$ substantially reduces fitting time, outweighing the small increase in optimization time at large budgets. At $n=2^{22}$, increasing $m$ from 1 to 8 reduces fitting time from 194.03 to 5.98 seconds, while optimization time rises from 0.11 to 0.21 seconds. Second, excessive partitioning leaves too few observations for each local model: at $n=2^{15}$, the mean gap rises from $10.84\%$ for $m=1$ to $49.96\%$ for $m=8$. Larger budgets allow more partitions to retain useful accuracy. Third, a larger budget can turn a speed--accuracy tradeoff into an improvement in both. Increasing $m$ from 1 to 8 at $n=2^{18}$ lowers the total time from 1.58 to 0.16 seconds but raises the mean gap from $0.27\%$ to $1.09\%$; at $n=2^{22}$, the same change lowers the total time from 194.15 to 6.18 seconds and reduces the gap from $0.14\%$ to $0.02\%$. Fourth, partitioning at large budgets can also reduce variability across replications, possibly through averaging local surrogates. At $n=2^{21}$, the gap changes from $0.14\pm0.01\%$ for $m=1$ to $0.03\pm0.00\%$ for $m=8$, where the zero half-width reflects rounding. These results support choosing the number of processors jointly with the budget to reduce computation while preserving decision quality.

\subsection{Inventory Applications}
\label{sec:inventory-applications}

We evaluate SK-CSO in two complementary inventory settings: a lost-sales system motivated by the   replenishment operations of a collaborating company and backlogging networks studied by \citet{rong2017heuristics}.
Both inventory experiments use Algorithm~\ref{alg:sk_cso_parallel}, with $m=1$
corresponding to the nonparallel case. These settings allow us to evaluate SK-CSO in both a practically motivated application and established inventory models from the literature.

\subsubsection{Lost-sales inventory systems.}
\label{subsec:lost-sales-experiments}

We use the lost-sales system in Section~\ref{sec: inventory_application} with $J=6$ RDCs. The decision and context vectors are $\mathbf z=((s^j,\Delta^j):j=0,\ldots,J)$ and $\mathbf x=(\mu_j:j=1,\ldots,J)$, respectively, where $\Delta^j=S^j-s^j\geq0$ is the difference between the order-up-to level and the reorder point at location $j$. This gives $d_{\mathbf z}=14$ and $d_{\mathbf x}=6$. The context components are drawn independently from $\mu_j\sim\mathcal U[5,15]$, and demand follows a normal distribution clipped at zero. The system dynamics are provided in \ref{app:inventory_dynamics}.

\begin{figure}[!t]
    \centering
    \includegraphics[width=\textwidth]{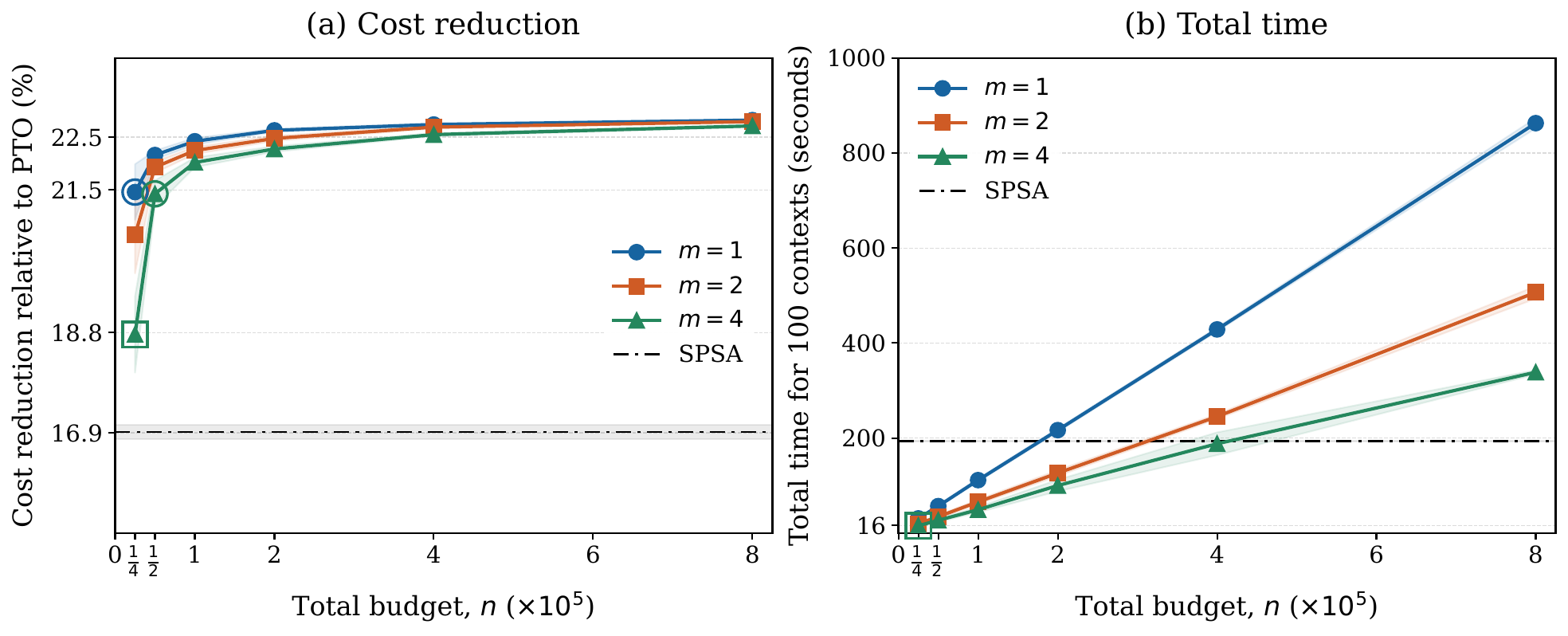}
    \caption{Cost performance and computational efficiency in the lost-sales inventory system.}
    \label{fig:lost-sales-gap-time}
\end{figure}

We compare SK-CSO with two benchmark methods. The first is a moment-based PTO heuristic for the Alibaba replenishment setting discussed by~\cite{liu2023ai}; the second is SPSA by~\cite{spall1992multivariate}, evaluated with ten starts. Details of both benchmarks and the experimental settings are provided in \ref{app:inventory_experiment_details}. Performance is evaluated on 100 shared test contexts with 10 macro-replications. For method $A\in\{\mathrm{SK\text{-}CSO},\mathrm{SPSA}\}$, the relative cost reduction against PTO is $\frac{C^{\mathrm{PTO}}(\mathbf x)-C^A(\mathbf x)}
{C^{\mathrm{PTO}}(\mathbf x)}\times100\%$,
where $C^A(\mathbf x)$ denotes the simulation estimate of expected total cost under method $A$ at context $\mathbf x$. The results are reported in Figure~\ref{fig:lost-sales-gap-time}.

Figure~\ref{fig:lost-sales-gap-time}(a) highlights the cost benefits of SK-CSO. First, SK-CSO outperforms PTO and SPSA across all tested simulation budgets. %
Second, maintaining a comparable cost reduction as the number of local surrogate models increases requires a less-than-proportional increase in the total simulation budget. For example, $m=1$ with $n=2.5\times10^4$ and $m=4$ with $n=5\times10^4$ achieve similar cost reduction performance, as highlighted by the corresponding circled points in Figure~\ref{fig:lost-sales-gap-time}(a). Thus, quadrupling the number of models requires only twice the data to maintain comparable decision quality, suggesting that partitioning can reduce the training burden per model with a moderate increase in simulation effort.

Figure~\ref{fig:lost-sales-gap-time}(b) examines whether these improvements in decision quality translate into computational benefits, accounting for offline simulation, training, and policy search across test contexts. First, compared with the test-function experiments reported in Table~\ref{tab:dc_tensor_gp_griewank_time}, the inventory application incurs substantial additional computational cost from simulating inventory dynamics to generate training responses. Second, even after including this offline cost, parallel SK-CSO already delivers better inventory decisions than SPSA at the smallest tested simulation budget, with substantially less total computation time. With $m=4$ and $n=2.5\times10^4$ (highlighted by square outlines in both panels), SK-CSO achieves a greater mean relative cost reduction against PTO than SPSA, while processing 100 contexts in a mean total time of approximately $16$s, including offline simulation and training, compared with about $200$s for SPSA. This represents a reduction of about $92\%$ in mean total time, demonstrating that improved decision quality can be attained without a large simulation budget.

\subsubsection{Backlogging inventory systems.}

Following \citet{rong2017heuristics}, we consider backlogging distribution networks with $E\in\{2,3\}$ echelons and $J\in\{2,4,6\}$ retailers, without fixed or variable ordering costs. Each network has one CDC; the 3-echelon networks additionally have $J/2$ intermediate warehouses, each serving two retailers. Let $\mathcal J$ denote all locations and $\mathcal L\subset\mathcal J$ the retailers. The decision vector is $\mathbf z=(S^j:j\in\mathcal J)$, where $S^j$ is the base-stock level at location $j$, and the context is $\mathbf x=((p_j)_{j\in\mathcal L},(L_j)_{j\in\mathcal J})$, comprising retailer backlog penalties and replenishment lead times at all locations. Retailer demand follows a Poisson process, unmet demand is backlogged, and holding costs apply to on-hand and in-transit inventory. Parameter values and context distributions are provided in Table~\ref{tab:setting_no_fixed_ordering} in \ref{app:inventory_experiment_details}.

\begin{table}[!t]
    \centering
    \renewcommand{\arraystretch}{0.98}
    \setlength{\aboverulesep}{0.25ex}
    \setlength{\belowrulesep}{0.35ex}
    \caption{Relative cost reductions (\%) of SK-CSO against RO and DA across budgets and network structures.}
    \label{tab:rong_joint}
    \vspace{-2pt}
    \begingroup
    \small
    \setlength{\tabcolsep}{5pt}
    \resizebox{\textwidth}{!}{%
        \begin{tabular}{@{}ccclrrrr@{}}
            \toprule
            \multirow{2}{*}{Budget $n$}
            & \multicolumn{2}{c}{Network}
            & \multirow{2}{*}{Benchmark}
            & \multicolumn{4}{c}{Processor count $m$} \\
            \cmidrule(lr){2-3}\cmidrule(lr){5-8}
            & Echelons & Retailers & & 1 & 2 & 4 & 6 \\
            \midrule
            \multirow{12}{*}{$1\times10^5$} & \multirow{6}{*}{2} & \multirow{2}{*}{2} & RO & $12.6\pm0.4$ & $12.1\pm0.4$ & $11.3\pm0.6$ & $10.2\pm0.8$ \\
            &  &  & DA & $14.3\pm0.4$ & $13.9\pm0.4$ & $13.1\pm0.6$ & $12.0\pm0.8$ \\
            \cmidrule(lr){3-8}
            &  & \multirow{2}{*}{4} & RO & $7.9\pm1.4$ & $7.4\pm1.3$ & $5.7\pm1.9$ & $4.4\pm2.6$ \\
            &  &  & DA & $12.0\pm1.4$ & $11.5\pm1.3$ & $9.8\pm1.9$ & $8.6\pm2.5$ \\
            \cmidrule(lr){3-8}
            &  & \multirow{2}{*}{6} & RO & $5.6\pm1.5$ & $2.6\pm1.0$ & $-0.4\pm0.7$ & $-2.6\pm0.7$ \\
            &  &  & DA & $10.8\pm1.5$ & $7.9\pm1.0$ & $5.1\pm0.7$ & $3.0\pm0.6$ \\
            \cmidrule(lr){2-8}
            & \multirow{6}{*}{3} & \multirow{2}{*}{2} & RO & $11.6\pm0.8$ & $11.6\pm0.4$ & $10.4\pm0.8$ & $9.6\pm0.9$ \\
            &  &  & DA & $10.6\pm0.8$ & $10.6\pm0.4$ & $9.4\pm0.9$ & $8.6\pm0.9$ \\
            \cmidrule(lr){3-8}
            &  & \multirow{2}{*}{4} & RO & $6.2\pm1.7$ & $4.5\pm1.4$ & $2.2\pm1.6$ & $0.0\pm2.0$ \\
            &  &  & DA & $5.7\pm1.7$ & $4.0\pm1.4$ & $1.6\pm1.6$ & $-0.6\pm2.0$ \\
            \cmidrule(lr){3-8}
            &  & \multirow{2}{*}{6} & RO & $1.8\pm1.9$ & $1.3\pm1.2$ & $-1.7\pm0.4$ & $-3.4\pm0.5$ \\
            &  &  & DA & $3.0\pm1.9$ & $2.4\pm1.2$ & $-0.5\pm0.4$ & $-2.2\pm0.5$ \\
            \midrule
            \multirow{12}{*}{$3\times10^5$} & \multirow{6}{*}{2} & \multirow{2}{*}{2} & RO & $13.1\pm0.3$ & $13.2\pm0.2$ & $12.8\pm0.3$ & $12.4\pm0.4$ \\
            &  &  & DA & $14.9\pm0.3$ & $15.0\pm0.2$ & $14.6\pm0.3$ & $14.2\pm0.4$ \\
            \cmidrule(lr){3-8}
            &  & \multirow{2}{*}{4} & RO & $10.0\pm0.8$ & $9.9\pm0.9$ & $9.0\pm1.0$ & $8.0\pm1.4$ \\
            &  &  & DA & $14.0\pm0.8$ & $13.9\pm0.8$ & $13.1\pm1.0$ & $12.1\pm1.4$ \\
            \cmidrule(lr){3-8}
            &  & \multirow{2}{*}{6} & RO & $7.7\pm1.6$ & $10.3\pm0.8$ & $9.9\pm0.4$ & $9.7\pm0.3$ \\
            &  &  & DA & $12.8\pm1.5$ & $15.2\pm0.8$ & $14.8\pm0.4$ & $14.6\pm0.3$ \\
            \cmidrule(lr){2-8}
            & \multirow{6}{*}{3} & \multirow{2}{*}{2} & RO & $13.2\pm0.4$ & $13.1\pm0.4$ & $12.5\pm0.4$ & $12.0\pm0.6$ \\
            &  &  & DA & $12.2\pm0.4$ & $12.1\pm0.4$ & $11.5\pm0.4$ & $11.0\pm0.6$ \\
            \cmidrule(lr){3-8}
            &  & \multirow{2}{*}{4} & RO & $9.0\pm1.0$ & $8.6\pm0.7$ & $6.2\pm1.4$ & $4.8\pm1.8$ \\
            &  &  & DA & $8.5\pm1.0$ & $8.0\pm0.7$ & $5.6\pm1.4$ & $4.2\pm1.8$ \\
            \cmidrule(lr){3-8}
            &  & \multirow{2}{*}{6} & RO & $3.9\pm1.2$ & $3.8\pm0.6$ & $2.3\pm0.4$ & $1.0\pm0.6$ \\
            &  &  & DA & $5.1\pm1.2$ & $4.9\pm0.6$ & $3.4\pm0.4$ & $2.2\pm0.6$ \\
            \bottomrule
    \end{tabular}}
    \endgroup
\end{table}

We compare SK-CSO with recursive optimization (RO) and decomposition-aggregation (DA), both developed by \citet{rong2017heuristics}, with implementation details provided in \ref{app:inventory_experiment_details}. For each network, we use simulation budgets $n\in\{1\times10^5, 3\times10^5\}$ and $m\in\{1,2,4,6\}$ local surrogate models, evaluated on 100 common test contexts over 10 macro-replications. Let $C^A(\mathbf x)$ denote the simulation estimate of expected accumulated holding and backlog costs under method $A$. The relative cost reduction against benchmark $B\in\{\mathrm{RO},\mathrm{DA}\}$ is $\frac{C^B(\mathbf x)-C^{\mathrm{SK\text{-}CSO}}(\mathbf x)}
{C^B(\mathbf x)}\times100\%$, with positive values favoring SK-CSO. Table~\ref{tab:rong_joint} reports the mean relative cost reductions with the $95\%$ confidence interval half-widths.

The results in Table~\ref{tab:rong_joint} highlight both the cost advantages of SK-CSO and the influence of network complexity on its data requirements. First, SK-CSO achieves positive mean relative cost reductions against both RO and DA in most tested configurations. At $n=3\times10^5$, all configurations outperform both RO and DA, highlighting the value of our method for inventory decisions. Second, the results suggest that more complex networks generally require larger simulation budgets to achieve comparable cost reductions. For example, with $m=4$, the 2-echelon, 4-retailer network achieves a mean relative cost reduction of $5.7\%$ against RO at $n=10^5$, while the 3-echelon network with the same number of retailers achieves a similar reduction of $6.2\%$ at $n=3\times10^5$. Thus, simulation budgets should account for network depth and size, with larger budgets allocated to more complex networks to maintain decision quality.

\section{Conclusion}
\label{sec: conclusion}
Motivated by replenishment planning for heterogeneous products in distribution inventory systems, this paper studies high-dimensional CSO. For static designs, covariance adjustment and sample allocation allow the divide-and-conquer estimator to match the full-data convergence-rate bound under a sufficient restriction on the growth of the number of local models. The analysis identifies how far partitioning can proceed for a given simulation budget, making the result useful for choosing the degree of parallelization. The hybrid sampling algorithm further allows sequential refinement within each local model. Numerical experiments show that appropriate partitioning can deliver substantial runtime savings while maintaining or improving average decision quality. The inventory application translates these gains into replenishment policies that reuse simulation information across products and achieve lower mean costs than benchmarks.

Two directions merit further study. First, contexts may be entire probability distributions, such as product demand distributions, rather than finite-dimensional parameters. Extending CSO to these inputs requires surrogate models and sampling designs that account for distributional similarity. Convergence guarantees must also account for errors in estimating the input distributions. Second, dimension reduction could simplify learning over high-dimensional context spaces while retaining information needed for good decisions. Future work could jointly design the representation, sampling strategy, and parallel architecture. The theoretical questions are how representation error affects the expected optimality gap and when convergence rates depend on the reduced dimension. The analysis could also clarify how dimension reduction changes the number of parallel models supported by a given simulation budget.

\bibliographystyle{informs2014}
\bibliography{reference}

\ECSwitch
\renewcommand{\theHsection}{EC.\arabic{section}}
\renewcommand{\theHsubsection}{\theHsection.\arabic{subsection}}
\renewcommand{\theHequation}{EC.\arabic{equation}}
\renewcommand{\theHlemma}{EC.\arabic{lemma}}
\renewcommand{\theHfigure}{EC.\arabic{figure}}
\renewcommand{\theHtable}{EC.\arabic{table}}
\ECHead{Online Supplement}
\hypertarget{ecompanion.start}{}
\section{Technical Supplements}\label{app:proofs}
\subsection{Proof of Lemma \ref{lem: discrete}}\label{proof: lemma_discrete}
The proof proceeds in two steps. We first establish that the posterior mean is
Lipschitz continuous in the decision variable, uniformly over the context
space, and determine the stochastic order of its Lipschitz constant. We then
use this result to compare the maximum approximation error over the continuous
decision space with the maximum error over its finite discretization. The
following auxiliary result adapts the argument of \cite{lederer2019uniform} to
the product kernel and Cartesian-product design used here.

\begin{lemma}\label{lem: Lipschitz}
Suppose that Assumption~\ref{assu: gaussian} holds, $k_\bz$ is Lipschitz continuous with constant $L_k$, and $|k_\bx(\bx,\bx')|\leq 1$. For every realized dataset $\mathcal D_n$, the posterior mean satisfies, uniformly over $\bx$,
\[
|\hat f(\bz;\bx)-\hat f(\bz';\bx)|
\leq L_{\hat f,n}\|\bz-\bz'\|_2
\]
for all $\bz,\bz'\in\mathcal Z$.
If $f$ is almost surely bounded on $\mathcal Z\times\mathcal X$ under the
fixed reference law and $\sigma^2>0$ is fixed, then
$L_{\hat f,n}=\mathcal O_{\mathbb P_0}(n\sigma^{-2})$.
\end{lemma}

\begin{proof}{\textbf{Proof.}}
Condition on a realized dataset $\mathcal D_n$. For a fixed context $\bx$, the
dependence of the posterior mean on $\bz$ enters through the covariance vector
$\bk_n(\bz,\bx)$, whereas
$(K_n+\sigma^2\mathbf I)^{-1}\hat{\mathbf f}_n$ is fixed. Thus,
Equation~\eqref{eqn:SK_mu_sigma} and the Cauchy--Schwarz inequality give, for
any $\bz,\bz'\in\mathcal Z$,
\begin{equation}\label{eqn: f_lip_1}
\begin{aligned}
|\hat f(\bz;\bx)-\hat f(\bz';\bx)|
&=\left|[\bk_n(\bz,\bx)-\bk_n(\bz',\bx)]^\top
(K_n+\sigma^2\mathbf I)^{-1}\hat{\mathbf f}_n\right|\\
&\leq \|\bk_n(\bz,\bx)-\bk_n(\bz',\bx)\|_2
\big\|(K_n+\sigma^2\mathbf I)^{-1}\hat{\mathbf f}_n\big\|_2,
\end{aligned}
\end{equation}
The first factor on the right-hand side measures how much the covariance
vector changes when the decision moves from $\bz$ to $\bz'$. The second factor
depends on the realized responses but not on either query decision. We first
bound the covariance-vector difference uniformly in $\bx$.

Write
$\bk_\bz(\bz)=(k_\bz(\bz,\bz_1),\ldots,k_\bz(\bz,\bz_{n_{\bz}^{\mathrm{full}}}))^\top$
and
$\bk_\bx(\bx)=(k_\bx(\bx,\bx_1),\ldots,k_\bx(\bx,\bx_{n_{\bx}^{\mathrm{full}}}))^\top$.
Under the product kernel and Cartesian-product design,
$\bk_n(\bz,\bx)=\bk_\bz(\bz)\otimes\bk_\bx(\bx)$. The identity
$\|\mathbf a\otimes\mathbf b\|_2^2
=\|\mathbf a\|_2^2\|\mathbf b\|_2^2$ therefore gives
\begin{equation}\label{eqn: proof_Lipschitz_kron}
\|\bk_n(\bz,\bx)-\bk_n(\bz',\bx)\|_2^2=\|[\bk_\bz(\bz)-\bk_\bz(\bz')]\otimes\bk_\bx(\bx)\|_2^2=\|\bk_\bz(\bz)-\bk_\bz(\bz')\|_2^2\|\bk_\bx(\bx)\|_2^2.
\end{equation}
Because every entry of $\bk_\bx(\bx)$ has absolute value at most one, its
squared Euclidean norm is at most $n_{\bx}^{\mathrm{full}}$. Similarly, applying the Lipschitz
property of $k_\bz$ to each of the $n_{\bz}^{\mathrm{full}}$ entries of
$\bk_\bz(\bz)-\bk_\bz(\bz')$ gives
\begin{equation*}
\begin{aligned}
\|\bk_\bx(\bx)\|_2^2
&=\sum_{i=1}^{n_{\bx}^{\mathrm{full}}}k_\bx^2(\bx,\bx_i)\leq n_{\bx}^{\mathrm{full}},\\
\|\bk_\bz(\bz)-\bk_\bz(\bz')\|_2^2
&=\sum_{j=1}^{n_{\bz}^{\mathrm{full}}}|k_\bz(\bz,\bz_j)-k_\bz(\bz',\bz_j)|^2\leq n_{\bz}^{\mathrm{full}} L_k^2\|\bz-\bz'\|_2^2.
\end{aligned}
\end{equation*}
These bounds hold for every context $\bx$, which is what makes the resulting
Lipschitz constant uniform over the context space. Substituting them into
Equation~\eqref{eqn: proof_Lipschitz_kron} and using
$n=n_{\bx}^{\mathrm{full}} n_{\bz}^{\mathrm{full}}$ yields
\begin{equation}\label{eqn: proof_Lipschitz_3}
\|\bk_n(\bz,\bx)-\bk_n(\bz',\bx)\|_2
\leq\sqrt n L_k\|\bz-\bz'\|_2.
\end{equation}
Combining Equations~\eqref{eqn: f_lip_1} and~\eqref{eqn: proof_Lipschitz_3}, we obtain
\begin{equation}\label{eqn: proof_Lipschitz_mean}
|\hat f(\bz;\bx)-\hat f(\bz';\bx)|
\leq \sqrt n L_k
\big\|(K_n+\sigma^2\mathbf I)^{-1}\hat{\mathbf f}_n\big\|_2
\|\bz-\bz'\|_2.
\end{equation}
Therefore, a valid data-dependent Lipschitz constant is
\[
L_{\hat f,n}
=\sqrt n L_k\big\|(K_n+\sigma^2\mathbf I)^{-1}\hat{\mathbf f}_n\big\|_2.
\]

It remains to determine the stochastic order of this data-dependent constant.
This requires separate bounds on the inverse covariance matrix and on the
response vector. By submultiplicativity of the spectral norm,
\begin{equation}\label{eqn: proof_Lipschitz_vector}
\big\|(K_n+\sigma^2\mathbf I)^{-1}\hat{\mathbf f}_n\big\|_2\leq\big\|(K_n+\sigma^2\mathbf I)^{-1}\big\|_2\|\hat{\mathbf f}_n\|_2=\frac{\|\hat{\mathbf f}_n\|_2}{\lambda_{\min}(K_n)+\sigma^2}\leq\sigma^{-2}\|\hat{\mathbf f}_n\|_2.
\end{equation}
Here, $K_n$ is positive semidefinite, so every eigenvalue of
$K_n+\sigma^2\mathbf I$ is at least $\sigma^2$. Consequently, the largest
eigenvalue of its inverse is at most $\sigma^{-2}$, which justifies the last
inequality.

We next bound the response vector. Write
$\hat{\mathbf f}_n=\mathbf f_n+\boldsymbol\epsilon_n$, where $\mathbf f_n$ contains the true objective values at the sampled inputs and $\boldsymbol\epsilon_n$ is the simulation-noise vector.
Let $B:=\sup_{(\bz,\bx)\in\mathcal Z\times\mathcal X}|f(\bz;\bx)|$.
This random variable is almost surely finite and does not depend on $n$
under the fixed reference law, so $B=\mathcal O_{\mathbb P_0}(1)$. Thus,
\[
\|\hat{\mathbf f}_n\|_2
\leq B\sqrt n+\|\boldsymbol\epsilon_n\|_2,
\qquad
\mathrm E_0\|\boldsymbol\epsilon_n\|_2^2=n\sigma^2.
\]
In particular, for any $M>0$, Markov's inequality gives
\[
\mathbb P_0\!\left(\|\boldsymbol\epsilon_n\|_2>M\sqrt n\right)
\leq\frac{\sigma^2}{M^2}.
\]
For any prescribed probability level, the right-hand side can be made
arbitrarily small by choosing $M$ sufficiently large. Because $\sigma^2$ is
fixed, this proves
$\|\boldsymbol\epsilon_n\|_2=\mathcal O_{\mathbb P_0}(\sqrt n)$.
Together with $B=\mathcal O_{\mathbb P_0}(1)$, this implies
$\|\hat{\mathbf f}_n\|_2=\mathcal O_{\mathbb P_0}(\sqrt n)$. Combining this
result with the inverse-matrix bound in
Equation~\eqref{eqn: proof_Lipschitz_vector} yields
\begin{equation}\label{eqn: proof_Lipschitz_order}
\big\|(K_n+\sigma^2\mathbf I)^{-1}\hat{\mathbf f}_n\big\|_2=\mathcal O_{\mathbb P_0}(\sqrt n\,\sigma^{-2}),\qquad L_{\hat f,n}=\mathcal O_{\mathbb P_0}(n\sigma^{-2}).
\end{equation}
The first factor $\sqrt n$ in the last display arises from the change in the
kernel vector, while the second factor of order $\sqrt n$ arises from the
Euclidean norm of the response vector. Their product gives the asserted order
$\mathcal O_{\mathbb P_0}(n\sigma^{-2})$, completing the proof.
\end{proof}

\begin{proof}{\textbf{Proof of Lemma~\ref{lem: discrete}.}}
The fixed Mat\'ern decision kernel with $v>1$ is Lipschitz on the compact
decision domain, and normalization of the context kernel gives
$|k_\bx(\bx,\bx')|\leq1$ by the covariance Cauchy--Schwarz inequality.
Assumption~\ref{assu: bounded_gradient} also ensures that $f$ is almost
surely bounded on $\mathcal Z\times\mathcal X$. Hence the auxiliary lemma
applies with fixed $\sigma^2>0$.
Fix an arbitrary context $\bx\in\mathcal X$ and define
\[
g_\bx(\bz):=f(\bz;\bx)-\hat f(\bz;\bx).
\]
Thus, $|g_\bx(\bz)|$ is precisely the pointwise approximation error at
decision $\bz$. The goal is to compare its maximum over $\mathcal Z$ with its
maximum over the finite grid $\mathcal Z^D$.

By Assumption~\ref{assu: bounded_gradient} and Lemma~\ref{lem: Lipschitz}, $g_\bx$ is continuous on the compact decision space $\mathcal Z$. Hence its absolute value attains a maximum. Choose
\[
\bz^\dagger(\bx)\in\arg\max_{\bz\in\mathcal Z}|g_\bx(\bz)|.
\]
Let $[\bz^\dagger(\bx)]$ be a nearest point to $\bz^\dagger(\bx)$ in the grid $\mathcal Z^D$. By the definition of the fill distance,
\begin{equation}\label{eqn: nearest_grid_point}
\|\bz^\dagger(\bx)-[\bz^\dagger(\bx)]\|_2\leq\tau_N.
\end{equation}
The continuous maximum may not occur on the grid, but its nearest grid point
is at most $\tau_N$ away. To quantify the resulting difference in errors, use
the reverse triangle inequality $|a|-|b|\leq|a-b|$ with
$a=g_\bx(\bz^\dagger(\bx))$ and
$b=g_\bx([\bz^\dagger(\bx)])$, followed by the ordinary triangle inequality:
\[
\begin{aligned}
|g_\bx(\bz^\dagger(\bx))|-|g_\bx([\bz^\dagger(\bx)])|
&\leq |g_\bx(\bz^\dagger(\bx))-g_\bx([\bz^\dagger(\bx)])|\\
&\leq |f(\bz^\dagger(\bx);\bx)-f([\bz^\dagger(\bx)];\bx)|
+|\hat f(\bz^\dagger(\bx);\bx)-\hat f([\bz^\dagger(\bx)];\bx)|.
\end{aligned}
\]
Take $L_f=L$, the almost surely finite random Lipschitz constant in
Assumption~\ref{assu: bounded_gradient}. This same constant bounds the
variation of $f(\cdot;\bx)$ in the decision variable for every context $\bx$.
Applying the Lipschitz bounds and Equation~\eqref{eqn: nearest_grid_point} to the preceding display yields
\begin{equation}\label{eqn: continuous_discrete_difference}
|g_\bx(\bz^\dagger(\bx))|-|g_\bx([\bz^\dagger(\bx)])|
\leq(L_f+L_{\hat f,n})\tau_N.
\end{equation}
Equation~\eqref{eqn: continuous_discrete_difference} shows that replacing the
continuous maximizer by its nearest grid point incurs at most the
discretization penalty $(L_f+L_{\hat f,n})\tau_N$. Using the definition of
$\bz^\dagger(\bx)$ and the fact that
$[\bz^\dagger(\bx)]\in\mathcal Z^D$, we therefore obtain
\begin{equation}\label{eqn: maxerror_dis_con}
\begin{aligned}
\|f(\cdot;\bx)-\hat f(\cdot;\bx)\|_{\mathcal L_\infty}
&=\sup_{\bz\in\mathcal Z}|g_\bx(\bz)|=|g_\bx(\bz^\dagger(\bx))|\\
&\leq |g_\bx([\bz^\dagger(\bx)])|+(L_f+L_{\hat f,n})\tau_N\\
&\leq \sup_{\bz\in\mathcal Z^D}|f(\bz;\bx)-\hat f(\bz;\bx)|
 +(L_f+L_{\hat f,n})\tau_N.
\end{aligned}
\end{equation}
The context $\bx$ was arbitrary, and both Lipschitz constants are uniform
over $\mathcal X$, so the inequality holds simultaneously for every context.
Under the fixed reference law, $L_f$ is almost surely finite and does not
depend on $n$, giving $L_f=\mathcal O_{\mathbb P_0}(1)$.
Combining this with Lemma~\ref{lem: Lipschitz} and fixed $\sigma^2>0$ yields
$L_n:=L_f+L_{\hat f,n}=\mathcal O_{\mathbb P_0}(n\sigma^{-2})$.
Equation~\eqref{eqn: maxerror_dis_con} is therefore the claimed bound.
\end{proof}

\subsection{Proof of Lemma \ref{lem: sup_bound_z}}\label{proof: sup_bound_z}
\begin{proof}{\textbf{Proof.}}
We prove a variance bound that is uniform in the noise variance. For any $\lambda>0$, let $\sigma_{n,\lambda}^2$ and $\sigma_{n_{\bx}^{\mathrm{full}},\lambda}^2$ denote the kernel-matrix posterior variances formed with $k$ and $k_\bx$, respectively, and noise variance $\lambda$. We show that
\begin{equation}\label{eqn: refined_decision_variance}
\sup_{\bz\in\mathcal Z}\sigma_{n,\lambda}^2(\bz,\bx)
\leq C_v\left[\tau_\bz^{2v}+\sigma_{n_{\bx}^{\mathrm{full}},\lambda}^2(\bx)\right],
\end{equation}
where $C_v$ is independent of the input design and $\lambda$.

Fix the input design and let $q=\lfloor v\rfloor$, so that $q+1>v$.
A box satisfies an interior cone condition. For sufficiently small
$\tau_\bz$, local polynomial reproduction
\citep[Theorem~3.14]{wendland2005scattered} therefore gives, for each $\bz$,
weights $a_j$ satisfying
\[
\sum_j a_j p(\bz_j)=p(\bz)\quad(\deg p\leq q),\qquad
\sum_j|a_j|\leq C_v,\qquad
 a_j=0\ \text{if }\|\bz_j-\bz\|_2>C_v\tau_\bz.
\]
These properties require no separation condition on the design; repeated
locations can be ignored for this comparison. Write $K_{ZZ}$ and
$\bk_Z(\bz)$ for the decision kernel matrix and covariance vector.
The Mat\'ern spectral density satisfies
$S_\bz(\omega)\leq C_v(1+\|\omega\|_2^2)^{-(v+d_\bz/2)}$.
Polynomial reproduction cancels the degree-$q$ Taylor terms of the
Fourier functions, while the bounded sum of absolute weights controls
all frequencies. Hence
\[
\begin{aligned}
r_\bz&:=1-2\mathbf a^\top\bk_Z(\bz)+\mathbf a^\top K_{ZZ}\mathbf a\\
&=\int\left|e^{i\omega^\top\bz}-\sum_j a_j e^{i\omega^\top\bz_j}\right|^2
S_\bz(\omega)\,d\omega\\
&\leq C_v\int\min\{1,(\tau_\bz\|\omega\|_2)^{2(q+1)}\}
(1+\|\omega\|_2^2)^{-(v+d_\bz/2)}\,d\omega
\leq C_v\tau_\bz^{2v}.
\end{aligned}
\]
The last step splits the integral at $\|\omega\|_2=\tau_\bz^{-1}$;
the choice $q+1>v$ also covers integer $v$ without a logarithmic term.

Set $\mathbf b=(K_{XX}+\lambda I)^{-1}\bk_X(\bx)$ and
$r_\bx=1-2\mathbf b^\top\bk_X(\bx)+\mathbf b^\top K_{XX}\mathbf b$.
Then
$r_\bx+\lambda\|\mathbf b\|_2^2=\sigma_{n_{\bx}^{\mathrm{full}},\lambda}^2(\bx)$.
The variance $\sigma_{n,\lambda}^2$ is the minimum of the latent-error
quadratic form plus the noise contribution over all linear prediction
weights. Compare it with the product weights $a_jb_i$. Split their latent
error into the decision interpolation error and the weighted sum of context
prediction errors. The product kernel and $(u+w)^2\leq2u^2+2w^2$ give
\[
\begin{aligned}
\sigma_{n,\lambda}^2(\bz,\bx)
&\leq 2r_\bz+2(\mathbf a^\top K_{ZZ}\mathbf a)r_\bx
+\lambda\|\mathbf a\|_2^2\|\mathbf b\|_2^2\\
&\leq C_v\tau_\bz^{2v}+C_v(r_\bx+\lambda\|\mathbf b\|_2^2)
=C_v\left[\tau_\bz^{2v}+\sigma_{n_{\bx}^{\mathrm{full}},\lambda}^2(\bx)\right].
\end{aligned}
\]
Here $\mathbf a^\top K_{ZZ}\mathbf a\leq(\sum_j|a_j|)^2\leq C_v$
and $\|\mathbf a\|_2^2\leq C_v$. Thus the constants are uniform in $\lambda$.
For fill distances above the fixed threshold, the same bound follows
from $\sigma_{n,\lambda}^2\leq1$ after increasing $C_v$.
The argument is a kernel-matrix inequality for every realized design,
so it also applies to adaptively selected inputs.
Taking $\lambda=\sigma^2$ and using $\sqrt{a+b}\leq\sqrt a+\sqrt b$ for $a,b\geq0$ yields the standard-deviation bound in Lemma~\ref{lem: sup_bound_z}, after adjusting $C_v$.
\end{proof}

\subsection{Proof of Proposition~\ref{prop: sup_bound}}
\label{proof: thm_sup_bound}
We first bound the context posterior variance from Lemma~\ref{lem: sup_bound_z}.
The bound is uniform in the noise variance, as required for the later
divide-and-conquer analysis.

\begin{lemma}\label{lem: context_spectral}
Let $\mathbf X\sim\mathrm P$ be a new context independent of the training
sample $\mathcal X_n$. If $n_{\bx}^{\mathrm{full}}\to\infty$ with $n_{\bx}^{\mathrm{full}}/\sigma^2\geq1$, then
\begin{equation}\label{eqn: context_spectral}
\mathrm E_{\mathbf X}\!\left[\sigma_{n_{\bx}^{\mathrm{full}}}^2(\mathbf X)\mid\mathcal X_n\right]
=\mathcal O_{\mathbb P_0}\!\left(
\left(\frac{\sigma^2}{n_{\bx}^{\mathrm{full}}}\right)^{\frac{2v}{2v+d_\bx}}
+\left(\frac{\log(2n_{\bx}^{\mathrm{full}})}{n_{\bx}^{\mathrm{full}}}\right)^{\frac{2v}{d_\bx}}
\right).
\end{equation}
\end{lemma}

\begin{proof}{\textbf{Proof of Lemma~\ref{lem: context_spectral}.}}
Consider a context process $h\sim\mathrm{GP}(0,k_\bx)$ and observations
$Y_i=h(X_i)+\xi_i$, $i=1,\ldots,n_{\bx}^{\mathrm{full}}$, where the $X_i$ are i.i.d.
with distribution $\mathrm P$ and the $\xi_i$ are independent
$\mathcal N(0,\sigma^2)$ noises. The context sample, $h$, and the noise
vector are mutually independent. Write $X=(X_1,\ldots,X_{n_{\bx}^{\mathrm{full}}})$,
$Y=(Y_1,\ldots,Y_{n_{\bx}^{\mathrm{full}}})^\top$, and
$\xi=(\xi_1,\ldots,\xi_{n_{\bx}^{\mathrm{full}}})^\top$.
The new context $\mathbf X$ is independent of $(h,X,\xi)$, and
$\|\cdot\|_\mathrm P$ denotes the $L_2(\mathrm P)$ norm.
We bound the expected posterior variance by comparing the Bayes risk of
the posterior mean with that of a piecewise-polynomial estimator.

\emph{Step 1: Construct the approximation space.}
Fix the polynomial degree $t=\lfloor v\rfloor$, so that $t+1>v$, and
let $R=\binom{d_\bx+t}{t}$. For an integer $K\geq1$, divide each side of
$\mathcal X$ into $K$ equal intervals. Let $V_K$ consist of polynomials
of total degree at most $t$ on each of the resulting $K^{d_\bx}$ cells, with
no continuity requirement between cells. Its dimension is $J=RK^{d_\bx}$.
Let $\psi_1,\ldots,\psi_J$ be an $L_2(\mathrm P)$-orthonormal basis of
$V_K$ and let $\Pi_K$ denote the corresponding orthogonal projection.
The space and basis do not depend on the observations.

For a polynomial $u$ of degree at most $t$ on a cell $B$, rescaling and
norm equivalence in the fixed-degree polynomial space give
\[
\sup_{\bx\in B}|u(\bx)|^2
\leq C|B|^{-1}\int_B |u(\bx)|^2\,d\bx
\leq C K^{d_\bx}\int_B |u(\bx)|^2\,d\mathrm P(\bx).
\]
The last inequality uses the positive lower bound on the context density.
Applying this bound cell by cell gives
\[
\sum_{j=1}^J\psi_j(\bx)^2
=\sup_{u\in V_K,\,\|u\|_\mathrm P=1}|u(\bx)|^2
\leq B_0J
\]
for $\mathrm P$-almost every $\bx$, where $B_0$ is fixed. Cell boundaries
have probability zero and may be assigned to adjacent cells arbitrarily.

\emph{Step 2: Bound the approximation error.}
The stationary Mat\'ern kernel on $\mathbb R^{d_\bx}$ has a spectral density
$S$ satisfying $S(\omega)\leq C(1+\|\omega\|_2^2)^{-(v+d_\bx/2)}$
\citep[Equation~(4.15)]{rasmussen2006gpml}. With the Fourier convention
$e_\omega(\bx)=\exp(i\omega^\top\bx)$, absorb the normalization constants
into $S$, so that $\int S(\omega)\,d\omega=1$.
On each cell, the Taylor polynomial of $e_\omega$ about the cell center
has degree $t$ and remainder bounded by
$C(K^{-1}\|\omega\|_2)^{t+1}$. Comparing the orthogonal projection with
these cellwise polynomials, and also with the zero function, gives
\[
\|(I-\Pi_K)e_\omega\|_\mathrm P^2
\leq C\min\{1,(K^{-1}\|\omega\|_2)^{2(t+1)}\},
\]
where $\Pi_K$ is extended to complex-valued functions by linearity.
The spectral representation of the covariance and Tonelli's theorem
therefore imply
\[
T_J:=\mathrm E_h\|h-\Pi_Kh\|_\mathrm P^2
=\int_{\mathbb R^{d_\bx}}\|(I-\Pi_K)e_\omega\|_\mathrm P^2 S(\omega)\,d\omega
\leq C K^{-2v}=C J^{-2v/d_\bx}.
\]
For the last inequality, split the integral at $\|\omega\|_2=K$.
Its low-frequency part is bounded by
$C K^{-2(t+1)}[1+\int_1^K u^{2(t+1)-2v-1}\,du]\leq C K^{-2v}$,
and its high-frequency part by
$C\int_K^\infty u^{-2v-1}\,du=C K^{-2v}$.
The choice $t+1>v$ avoids a logarithmic loss when $v$ is an integer.
This argument expands the Fourier functions, not the GP sample paths.

\emph{Step 3: Compare Bayes risks.}
Write $h=\sum_{j=1}^J\theta_j\psi_j+g_J$, where $g_J=h-\Pi_Kh$.
Let $\Phi_{ij}=\psi_j(X_i)$ and $H=\bigl(n_{\bx}^{\mathrm{full}}\bigr)^{-1}\Phi^\top\Phi$.
Coefficient estimation is stable on
$\mathcal G=\{\lambda_{\min}(H)\geq1/2\}$, where $\|H^{-1}\|\leq2$.
Since $\mathrm E_X H=I_J$ and each row of $\Phi$ has squared norm at most
$B_0J$, the matrix Chernoff bound \cite{tropp2012} gives
\begin{equation}\label{eqn: context_chernoff}
\mathbb P_X(\mathcal G^c)\leq J\exp\left(-\frac{n_{\bx}^{\mathrm{full}}}{8B_0J}\right).
\end{equation}
On $\mathcal G$, define $\widehat h_J=\sum_{j=1}^J\widehat\theta_j\psi_j$
with $\widehat\theta=H^{-1}\Phi^\top Y/n_{\bx}^{\mathrm{full}}$; on $\mathcal G^c$, set
$\widehat h_J=0$. Let $\mu_{n_{\bx}^{\mathrm{full}}}=\mathrm E[h\mid X,Y]$, where
$\mathrm E$ integrates the design, the GP, and the noise with
variance $\sigma^2$. Since the posterior covariance depends only on the
design, the conditional-expectation identity gives, for every
square-integrable estimator $\widetilde h$ measurable with respect to $(X,Y)$,
\begin{equation}\label{eqn: bayes_risk_projection}
\mathrm E\|h-\widetilde h\|_\mathrm P^2
=\mathrm E_{\mathcal X_n,\mathbf X}\!\left[\sigma_{n_{\bx}^{\mathrm{full}}}^2(\mathbf X)\right]
+\mathrm E\|\mu_{n_{\bx}^{\mathrm{full}}}-\widetilde h\|_\mathrm P^2.
\end{equation}
Taking $\widetilde h=\widehat h_J$ bounds the expected posterior variance
by the risk of this auxiliary estimator.

On $\mathcal G$, the coefficient error is
\[
\widehat\theta-\theta
=H^{-1}\Phi^\top g_J(X)/n_{\bx}^{\mathrm{full}}+H^{-1}\Phi^\top\xi/n_{\bx}^{\mathrm{full}}.
\]
Orthogonality gives
$\|h-\widehat h_J\|_\mathrm P^2=\|g_J\|_\mathrm P^2+\|\widehat\theta-\theta\|_2^2$
on $\mathcal G$. The cross term has zero expectation because the noise is
centered and independent of $(h,X)$, and $\mathcal G$ depends only on $X$.
For each design in $\mathcal G$, the noise contribution is
$(\sigma^2/n_{\bx}^{\mathrm{full}})\operatorname{tr}(H^{-1})\leq2\sigma^2 J/n_{\bx}^{\mathrm{full}}$.

For the residual contribution, on $\mathcal G$ we have
\[
\left\|H^{-1}\Phi^\top g_J(X)/n_{\bx}^{\mathrm{full}}\right\|_2^2
\leq4\left\|\Phi^\top g_J(X)/n_{\bx}^{\mathrm{full}}\right\|_2^2.
\]
Dropping the indicator of $\mathcal G$ bounds its expected contribution.
Conditional on $g_J$, the context draws are independent and
$\mathrm E_{\mathbf X}[\psi_j(\mathbf X)g_J(\mathbf X)\mid g_J]=0$
for every $j$, so
\[
\mathrm E_{h,X}\left\|\Phi^\top g_J(X)/n_{\bx}^{\mathrm{full}}\right\|_2^2
=\frac{1}{n_{\bx}^{\mathrm{full}}}\mathrm E_{h,\mathbf X}\!\left[g_J(\mathbf X)^2
\sum_{j=1}^J\psi_j(\mathbf X)^2\right]
\leq\frac{B_0J}{n_{\bx}^{\mathrm{full}}}T_J.
\]
Only orthogonality is needed here; the projected GP and its residual may
be dependent. On $\mathcal G^c$, the estimator is zero and contributes
$\mathbb P_X(\mathcal G^c)\mathrm E_h\|h\|_\mathrm P^2
=\mathbb P_X(\mathcal G^c)$, because the event depends only on the
design and the kernel is normalized. Combining the approximation,
coefficient estimation, and exceptional-event contributions gives
\begin{equation}\label{eqn: context_finite_spectral}
\mathrm E_{\mathcal X_n,\mathbf X}\!\left[\sigma_{n_{\bx}^{\mathrm{full}}}^2(\mathbf X)\right]
\leq T_J\left(1+\frac{4B_0J}{n_{\bx}^{\mathrm{full}}}\right)
+\frac{2\sigma^2 J}{n_{\bx}^{\mathrm{full}}}
+J\exp\left(-\frac{n_{\bx}^{\mathrm{full}}}{8B_0J}\right).
\end{equation}

\emph{Step 4: Choose the dimension and obtain the rate.}
Balance $J^{-2v/d_\bx}$ with $\sigma^2J/n_{\bx}^{\mathrm{full}}$, while limiting $J$ to
control the exceptional probability. Fix
$A\geq\max\{2,8B_0(2+2v/d_\bx)\}$ and set
\[
U=\min\left\{
\left(\frac{n_{\bx}^{\mathrm{full}}}{\sigma^2}\right)^{\frac{d_\bx}{2v+d_\bx}},
\frac{n_{\bx}^{\mathrm{full}}}{A\log(2n_{\bx}^{\mathrm{full}})}
\right\}.
\]
If $U\geq R$, choose
$K=\lfloor(U/R)^{1/d_\bx}\rfloor$ and $J=RK^{d_\bx}$, so that
$2^{-d_\bx}U\leq J\leq U$. It follows that
\[
T_J\leq C\left[\left(\frac{\sigma^2}{n_{\bx}^{\mathrm{full}}}\right)^{\frac{2v}{2v+d_\bx}}
+\left(\frac{\log(2n_{\bx}^{\mathrm{full}})}{n_{\bx}^{\mathrm{full}}}\right)^{\frac{2v}{d_\bx}}\right],
\qquad
\frac{\sigma^2 J}{n_{\bx}^{\mathrm{full}}}\leq \left(\frac{\sigma^2}{n_{\bx}^{\mathrm{full}}}\right)^{\frac{2v}{2v+d_\bx}}.
\]
Also $J/n_{\bx}^{\mathrm{full}}\leq1$ and
\[
J\exp\left(-\frac{n_{\bx}^{\mathrm{full}}}{8B_0J}\right)
\leq n_{\bx}^{\mathrm{full}}(2n_{\bx}^{\mathrm{full}})^{-A/(8B_0)}
\leq C \bigl(n_{\bx}^{\mathrm{full}}\bigr)^{-\frac{2v+d_\bx}{d_\bx}}
\leq C\left(\frac{\log(2n_{\bx}^{\mathrm{full}})}{n_{\bx}^{\mathrm{full}}}\right)^{\frac{2v}{d_\bx}}.
\]
Substituting into \eqref{eqn: context_finite_spectral} gives the mean bound
below when $U\geq R$. If $U<R$, either $n_{\bx}^{\mathrm{full}}/\sigma^2<R^{(2v+d_\bx)/d_\bx}$, in which case
$\left(\frac{\sigma^2}{n_{\bx}^{\mathrm{full}}}\right)^{\frac{2v}{2v+d_\bx}}$ is bounded away from zero, or
$n_{\bx}^{\mathrm{full}}/[A\log(2n_{\bx}^{\mathrm{full}})]<R$, which restricts $n_{\bx}^{\mathrm{full}}$ to a finite set. In the latter
case $[\log(2n_{\bx}^{\mathrm{full}})/n_{\bx}^{\mathrm{full}}]^{2v/d_\bx}$ is bounded away from zero. Since
$\sigma_{n_{\bx}^{\mathrm{full}}}^2(\bx)\leq1$, both cases are covered by increasing the same constant
$C$, independently of $n_{\bx}^{\mathrm{full}}$ and $\sigma^2$.
Thus, for every integer $n_{\bx}^{\mathrm{full}}\geq1$ and every $\sigma^2>0$ with
$n_{\bx}^{\mathrm{full}}/\sigma^2\geq1$,
\[
\mathrm E_{\mathcal X_n,\mathbf X}\!\left[\sigma_{n_{\bx}^{\mathrm{full}}}^2(\mathbf X)\right]
\leq C\left[
\left(\frac{\sigma^2}{n_{\bx}^{\mathrm{full}}}\right)^{\frac{2v}{2v+d_\bx}}
+\left(\frac{\log(2n_{\bx}^{\mathrm{full}})}{n_{\bx}^{\mathrm{full}}}\right)^{\frac{2v}{d_\bx}}
\right],
\]
where $C$ depends only on $v$, $d_\bx$, $\mathcal X$, the kernel length
scale, and the density bounds. Applying Markov's inequality to the
nonnegative random variable
$\mathrm E_{\mathbf X}[\sigma_{n_{\bx}^{\mathrm{full}}}^2(\mathbf X)\mid\mathcal X_n]$
proves \eqref{eqn: context_spectral} under the context marginal of $\mathbb P_0$.
\end{proof}

\begin{proof}{\textbf{Proof of Proposition~\ref{prop: sup_bound}.}}
The dimensions, kernel parameters, and $\sigma^2>0$ are fixed.
Let $\mathbf X\sim\mathrm P$ be a new context independent of $f$ and the data;
$\mathrm E_{\mathbf X}$ holds both fixed. The training contexts are drawn
independently of $f$ and the noise and remain fixed throughout sampling.
Every decision is evaluated at all training contexts, as in the full-data design of Section~\ref{subsec: sample_efficiency}.

Let $\mathcal D_n$ include the contexts and the complete ordered sampling
history. Given the history before a round, the next decision is fixed
and the new noises are independent Gaussian variables. Recursive Gaussian
updating therefore gives $f\mid\mathcal D_n$ a GP distribution with mean
$\hat f=\mathrm E_0[f\mid\mathcal D_n]$ and variance \eqref{eqn:SK_mu_sigma}.
This argument covers both static and sequential decisions.

Apply the mean bound established in the proof of
Lemma~\ref{lem: context_spectral}. Since $\sigma^2$ is fixed and
$[\log(2n_{\bx}^{\mathrm{full}})/n_{\bx}^{\mathrm{full}}]^{2v/d_\bx}=o(\bigl(n_{\bx}^{\mathrm{full}}\bigr)^{-2v/(2v+d_\bx)})$, the second term is absorbed by
the first as $n_{\bx}^{\mathrm{full}}\to\infty$, giving
\begin{equation}\label{eqn: full_context_variance}
\mathrm E_{\mathcal X_n,\mathbf X}\!\left[\sigma_{n_{\bx}^{\mathrm{full}}}^2(\mathbf X)\right]
\leq C \bigl(n_{\bx}^{\mathrm{full}}\bigr)^{-2v/(2v+d_\bx)}.
\end{equation}
Here $\sigma_{n_{\bx}^{\mathrm{full}}}^2$ is the context-only posterior variance defined in
Lemma~\ref{lem: sup_bound_z}. Let $\tau_\bz$ be the fill distance of the
final decision set; it may depend on the observations.
Lemma~\ref{lem: sup_bound_z}, applied with $\lambda=\sigma^2$,
holds for every realized Cartesian-product design and gives
\[
\sup_{\bz\in\mathcal Z}\sigma_n^2(\bz,\bx)
\leq C\left[\tau_\bz^{2v}+\sigma_{n_{\bx}^{\mathrm{full}}}^2(\bx)\right].
\]
Integrating over the new context while holding the history fixed yields
\begin{equation}\label{eqn: full_integrated_sd}
\mathrm E_{\mathbf X}\!\left[\sup_{\bz\in\mathcal Z}
\sigma_n(\bz,\mathbf X)\right]
\leq C\left(\tau_\bz^v+\mathrm E_{\mathbf X}
\sigma_{n_{\bx}^{\mathrm{full}}}(\mathbf X)\right).
\end{equation}

For a deterministic auxiliary grid $\mathcal Z^D$ of size $N$, the vector
$(f(\bz;\bx)-\hat f(\bz;\bx))_{\bz\in\mathcal Z^D}$, conditional on
$\mathcal D_n$, is centered Gaussian under the reference model. The
Gaussian maximum inequality does not require independence between its
coordinates and gives
\[
\mathrm E_0\!\left[\max_{\bz\in\mathcal Z^D}
|f(\bz;\bx)-\hat f(\bz;\bx)|\,\middle|\,\mathcal D_n\right]
\leq\sqrt{2\log(2N)}\sup_{\bz\in\mathcal Z}\sigma_n(\bz,\bx).
\]
Integrate over the new context and use \eqref{eqn: full_integrated_sd}.
Since $\tau_\bz$ is measurable with respect to $\mathcal D_n$, dividing by
$(\tau_\bz^v+\bigl(n_{\bx}^{\mathrm{full}}\bigr)^{-v/(2v+d_\bx)})\sqrt{\log(2N)}$ before taking expectations
over the history gives
\[
\begin{aligned}
\mathrm E_0\!\left[
\frac{\mathrm E_{\mathbf X}\max_{\bz\in\mathcal Z^D}
|f(\bz;\mathbf X)-\hat f(\bz;\mathbf X)|}
{(\tau_\bz^v+\bigl(n_{\bx}^{\mathrm{full}}\bigr)^{-v/(2v+d_\bx)})\sqrt{\log(2N)}}
\right]
&\leq C\left[1+\bigl(n_{\bx}^{\mathrm{full}}\bigr)^{v/(2v+d_\bx)}
\mathrm E_{\mathcal X_n,\mathbf X}\sigma_{n_{\bx}^{\mathrm{full}}}(\mathbf X)\right]
\leq C.
\end{aligned}
\]
The last inequality follows from \eqref{eqn: full_context_variance} and
Jensen's inequality. Markov's inequality applied to this nonnegative ratio
gives the required $\mathcal O_{\mathbb P_0}$ bound on the grid, including
when $\tau_\bz$ is random.
Lemma~\ref{lem: discrete} extends it to continuous decisions, with
discretization error $L_n\tau_N$, where
$L_n=\mathcal O_{\mathbb P_0}(n)$ because $\sigma^2$ is fixed.
Choose $N\asymp(n\,\bigl(n_{\bx}^{\mathrm{full}}\bigr)^{v/(2v+d_\bx)})^{d_\bz}$. Then
$\tau_N=\mathcal O(n^{-1}\bigl(n_{\bx}^{\mathrm{full}}\bigr)^{-v/(2v+d_\bx)})$ and
$L_n\tau_N=\mathcal O_{\mathbb P_0}(\bigl(n_{\bx}^{\mathrm{full}}\bigr)^{-v/(2v+d_\bx)})$.
Since $n_{\bx}^{\mathrm{full}}\leq n$ and the dimensions are fixed, $\log(2N)=\mathcal O(\log n)$.
Taking a measurable minimizer in \eqref{def:approximate},
Equation~\eqref{eqn: E-OptGap} now gives
\[
\mathrm{E\text{-}OptGap}(\hat f)
=\mathcal O_{\mathbb P_0}\!\left(
(\bigl(n_{\bx}^{\mathrm{full}}\bigr)^{-v/(2v+d_\bx)}+\tau_\bz^v)\sqrt{\log n}\right).
\]
No restriction on the number of sequential rounds is needed because the
final fill distance remains explicit in the bound.
\end{proof}
\subsection{Proof of Theorem~\ref{cor: sup_bound_grid}}
\label{proof: thm_sup_bound_grid}
\begin{proof}{\textbf{Proof.}}
The regular decision grid has fill distance $\mathcal O(\bigl(n_{\bz}^{\mathrm{full}}\bigr)^{-1/d_\bz})$. Proposition~\ref{prop: sup_bound} therefore gives
\[
\mathrm{E\text{-}OptGap}(\hat f)
=\mathcal O_{\mathbb P_0}\!\left(
[\bigl(n_{\bx}^{\mathrm{full}}\bigr)^{-v/(2v+d_\bx)}+\bigl(n_{\bz}^{\mathrm{full}}\bigr)^{-v/d_\bz}]\sqrt{\log n}\right).
\]
Under \eqref{eqn: allocation}, both terms in brackets have order
$n^{-v/(2v+d_\bx+d_\bz)}$, proving the theorem.
\end{proof}

\subsection{Proof of Proposition~\ref{prop: aggregate_fixed_parameters}}
\label{proof: aggregate_fixed_parameters}
\begin{proof}{\textbf{Proof.}}
Constants below are independent of $n,m,c_m$. Let $L_f$ denote the minimal Lipschitz constant of $f$. Assumption~\ref{assu: bounded_gradient} and Fernique's theorem give $\mathrm E_0L_f<\infty$ and $\mathrm E_0\|f\|_\infty^2<\infty$.

\emph{Step 1: Fixed-design variance bound.}
Condition on the input sets $\mathcal T$, which are independent of $f$ and the simulation noises. Each local decision grid has fill distance $\mathcal O((n_{\bz})^{-1/d_\bz})$.
At $t=(\bz,\bx)$, write
$\hat f_\ell(t)=\mathbf w_\ell(t)^\top(\mathbf f_\ell+\boldsymbol\epsilon_\ell)$,
where $\mathbf f_\ell$ and $\boldsymbol\epsilon_\ell$ are the local function
values and simulation noises, and
\[
\mathbf w_\ell(t)
=\left(K_\ell+\frac{\sigma^2}{c_m}\mathbf I\right)^{-1}\bk_\ell(t).
\]
Here $K_\ell$ and $\bk_\ell$ use the normalized kernel $k$.
For $b_\ell(t)=f(t)-\mathbf w_\ell(t)^\top\mathbf f_\ell$, the auxiliary
posterior variance with kernel $k$ and noise variance $\sigma^2/c_m$ satisfies
\begin{equation}\label{eqn: aggregate_variance_decomposition}
\widetilde s_\ell^2(t)
=1-\bk_\ell(t)^\top\mathbf w_\ell(t)
=\mathrm E_0[b_\ell(t)^2\mid\mathcal T]
+\frac{\sigma^2}{c_m}\|\mathbf w_\ell(t)\|_2^2.
\end{equation}

Averaging the local estimates gives the error
\[
g(t):=f(t)-\bar f(t)
=\frac1m\sum_{\ell=1}^m b_\ell(t)
-\frac1m\sum_{\ell=1}^m\mathbf w_\ell(t)^\top\boldsymbol\epsilon_\ell.
\]
Conditional on $\mathcal T$, $g$ is centered Gaussian. The residuals share
the same $f$, whereas the simulation noises are independent of $f$ and
across processors. Using
$(m^{-1}\sum_\ell b_\ell)^2\leq m^{-1}\sum_\ell b_\ell^2$ gives
\begin{equation}\label{eqn: aggregate_variance_bound}
V(t):=\operatorname{Var}_0(g(t)\mid\mathcal T)
\leq\frac1m\sum_{\ell=1}^m
\left[\mathrm E_0[b_\ell(t)^2\mid\mathcal T]
+\frac{\sigma^2}{m}\|\mathbf w_\ell(t)\|_2^2\right]
\leq\frac{\max\{1,c_m/m\}}{m}
\sum_{\ell=1}^m\widetilde s_\ell^2(t).
\end{equation}
The last step uses \eqref{eqn: aggregate_variance_decomposition}.

Applying the variance bound of Lemma~\ref{lem: sup_bound_z} to the local design
with $\lambda=\sigma^2/c_m$ and using the preceding fill-distance bound gives
\[
\sup_{\bz\in\mathcal Z}\widetilde s_\ell^2(\bz,\bx)
\leq C\left[(n_{\bz})^{-2v/d_\bz}+\widetilde\sigma_{n_{\bx},\ell}^2(\bx)\right],
\]
where $\widetilde\sigma_{n_{\bx},\ell}^2$ is the local context posterior
variance with noise variance $\sigma^2/c_m$.

\emph{Step 2: Uniform error bound.}
Since $c_mn_{\bx}\to\infty$, we have $q:=c_mn/m\to\infty$.
Choose a deterministic decision grid $\mathcal G_h$ with fill distance at most
$h=q^{-2}(c_mn_{\bx})^{-v/(2v+d_\bx)}$ and
$N_h:=|\mathcal G_h|=\mathcal O(h^{-d_\bz})$.
Then $\log(2N_h)=\mathcal O(\log q)$.
Conditional on $\mathcal T$, the Gaussian maximum inequality bounds
$\mathrm E_0[\max_{\bz\in\mathcal G_h}|g(\bz,\bx)|\mid\mathcal T]$
by $\sqrt{2\log(2N_h)}$ times the largest conditional standard deviation.
The mean bound in the proof of Lemma~\ref{lem: context_spectral} is uniform in
noise variance and applies to the local context sample with $\sigma^2/c_m$, since
$c_mn_{\bx}/\sigma^2\to\infty$. Integrating over the input sets and an
independent context, and using Jensen's inequality, gives
\[
\mathrm E_0\mathrm E_{\mathbf X}\max_{\bz\in\mathcal G_h}|g(\bz,\mathbf X)|
\leq C\sqrt{\max\{1,c_m/m\}\log q}\left[
(c_mn_{\bx})^{-\frac{v}{2v+d_\bx}}
+\left(\frac{\log(2n_{\bx})}{n_{\bx}}\right)^{\frac{v}{d_\bx}}
+(n_{\bz})^{-v/d_\bz}\right].
\]
For processor $\ell$, let
$\mathbf Y_\ell:=\mathbf f_\ell+\boldsymbol\epsilon_\ell$
denote the vector of observed simulation responses. The response vectors satisfy $\mathrm E_0\|\mathbf Y_\ell\|_2^2\leq Cn/m$.
The regularized inverse has norm at most $c_m/\sigma^2$; thus the argument
of Lemma~\ref{lem: discrete} gives
$\mathrm E_0L_{f-\bar f}\leq C(1+q)$ uniformly over contexts.
Extending from $\mathcal G_h$ to $\mathcal Z$ adds expected error at most
$Ch(1+q)\leq C(c_mn_{\bx})^{-v/(2v+d_\bx)}$, which is absorbed by the preceding bound.
Equation~\eqref{eqn: E-OptGap} bounds the expected optimality gap by twice this
integrated uniform error. Nonnegativity and Markov's inequality give the
asserted $\mathcal O_{\mathbb P_0}$ bound.
\end{proof}
\subsection{Proof of Proposition~\ref{prop: sup_bound_grid_parallel}}
\label{proof: prop_sup_bound_grid_parallel}
\begin{proof}{\textbf{Proof.}}
Since $n/m\to\infty$ and $c_m\geq1$, we have $nc_m/m\to\infty$.
Allocation~\eqref{eqn: allocation_parallel} gives
\[
(c_mn_{\bx})^{-\frac{v}{2v+d_\bx}}
\asymp(n_{\bz})^{-v/d_\bz}
\asymp\left(\frac{nc_m}{m}\right)^{-\frac{v}{2v+d_\bx+d_\bz}}.
\]
In particular, $c_mn_{\bx}\to\infty$ and $n_{\bz}\to\infty$.
The growth condition also implies $n_{\bx}\to\infty$ and makes the
additional context term negligible, since
\[
\frac{[\log(2n_{\bx})/n_{\bx}]^{v/d_\bx}}
{(c_mn_{\bx})^{-v/(2v+d_\bx)}}
\leq C\left[
c_m\left(\frac{nc_m}{m}\right)^{-\frac{2v}{2v+d_\bx+d_\bz}}
\log\left(\frac{nc_m}{m}\right)
\right]^{v/d_\bx}\longrightarrow0.
\]
Substituting these orders into Proposition~\ref{prop: aggregate_fixed_parameters},
whose grid condition is inherited, yields
\eqref{eqn: aggregate_coordinated_rate}.
The rate tends to zero by \eqref{eqn: parallel_growth_condition} and
$\max\{1,c_m/m\}\leq c_m$.

For any allocation with $mn_{\bx} n_{\bz}=n$, the weighted geometric mean
inequality gives
\[
(c_mn_{\bx})^{-\frac{v}{2v+d_\bx}}+(n_{\bz})^{-v/d_\bz}
\geq(c_mn_{\bx} n_{\bz})^{-\frac{v}{2v+d_\bx+d_\bz}}
=\left(\frac{nc_m}{m}\right)^{-\frac{v}{2v+d_\bx+d_\bz}}.
\]
Thus \eqref{eqn: allocation_parallel} minimizes the order of this upper
bound.
\end{proof}

\subsection{Proof of Theorem~\ref{thm: preserve_full_rate}}
\label{proof: preserve_full_rate}
\begin{proof}{\textbf{Proof.}}
We verify the conditions of Proposition~\ref{prop: sup_bound_grid_parallel}.
Since $c_m\asymp m$, we have $nc_m/m\asymp n$, and the stated allocations
satisfy \eqref{eqn: allocation_parallel}. The restriction on $m$ implies
$n/m\to\infty$, $n_{\bx},n_{\bz}\to\infty$, and
\[
c_m\left(\frac{nc_m}{m}\right)^{-\frac{2v}{2v+d_\bx+d_\bz}}
\log\left(\frac{nc_m}{m}\right)
\asymp m n^{-\frac{2v}{2v+d_\bx+d_\bz}}\log n\longrightarrow0,
\]
so \eqref{eqn: parallel_growth_condition} holds. Also,
$c_mn_{\bx}\asymp n^{(2v+d_\bx)/(2v+d_\bx+d_\bz)}\to\infty$.

The grid-sampling assumption is given, so all conditions of
Proposition~\ref{prop: sup_bound_grid_parallel} hold. Since $nc_m/m\asymp n$ and
$\max\{1,c_m/m\}=\mathcal O(1)$, its bound becomes
\[
\mathrm{E\text{-}OptGap}(\bar f)
=\mathcal O_{\mathbb P_0}\!\left(
n^{-\frac{v}{2v+d_\bx+d_\bz}}\sqrt{\log n}\right),
\]
the same rate as in Theorem~\ref{cor: sup_bound_grid}.
\end{proof}

	\section{Inventory Model and System Dynamics}
\label{app:inventory_dynamics}

We consider the finite-horizon, periodic-review lost-sales system introduced in Section~\ref{sec: inventory_application}. The network consists of one CDC, indexed by $0$, and $J$ RDCs, indexed by $j=1,\ldots,J$. The CDC receives replenishments from an outside supplier and supplies the RDCs, which serve customer demand. Each location follows an $(s,S)$ policy, and unmet customer demand is lost. The following description specifies how demand, replenishment, and inventory movements determine the system state and cost over $T$ periods for a given context $\bx$ and policy $\bz$.

The system state records on-hand inventory and outstanding shipments at each location. At the beginning of period $t$, scheduled shipments arrive; let $I_t^j$ denote the resulting on-hand inventory and $P_{t,\ell}^j$ the pipeline quantity due in $\ell$ periods, where $\ell=1,\ldots,\bar L$ and $\bar L$ is the maximum replenishment lead time. Initial on-hand and pipeline inventories are zero. We suppress dependence on $\bx$ and write $v^+=\max\{v,0\}$. Starting from this post-arrival state, each period proceeds through the following three steps.

\begin{enumerate}
    \item \textbf{Demand fulfillment and inventory positions.}
    Customer demand is served from the on-hand inventory at each RDC, and unmet demand is recorded as lost sales. For nonnegative demand $D_t^j$, lost sales and remaining inventory are
    $$
    U_t^j=(D_t^j-I_t^j)^+,
    \qquad
    \widetilde I_t^j=(I_t^j-D_t^j)^+,
    \qquad j=1,\ldots,J.
    $$
    The CDC does not serve customer demand directly, so $\widetilde I_t^0=I_t^0$. Combining the remaining on-hand inventory with outstanding shipments gives the post-demand inventory positions
    $$
    \widetilde{IP}_t^j=\widetilde I_t^j+
    \sum_{\ell=1}^{\bar L}P_{t,\ell}^j,
    \qquad j=0,\ldots,J.
    $$
    The CDC's network echelon position is $\widetilde{EIP}_t^0=\sum_{j=0}^J\widetilde{IP}_t^j$.

    \item \textbf{Replenishment requests and shipment allocation.}
    Replenishment requests are determined by the $(s,S)$ policy using each RDC's inventory position and the CDC's network echelon position:
    $$
    \begin{aligned}
    a_t^j&=(S^j-\widetilde{IP}_t^j)^+
    \mathbbm{1}_{\{\widetilde{IP}_t^j<s^j\}},
    &&j=1,\ldots,J,\\
    a_t^0&=(S^0-\widetilde{EIP}_t^0)^+
    \mathbbm{1}_{\{\widetilde{EIP}_t^0<s^0\}}.
    \end{aligned}
    $$
    The outside supplier fills the CDC request. The CDC fills RDC requests in full when its on-hand inventory is sufficient and otherwise allocates that inventory in proportion to the requests. Writing $A_t=\sum_{j=1}^J a_t^j$, the actual shipment to RDC $j$ is
    $$
    q_t^j=\begin{cases}
        a_t^j, & A_t\leq\widetilde I_t^0,\\[2pt]
        (a_t^j/A_t)\widetilde I_t^0, & A_t>\widetilde I_t^0.
    \end{cases}
    $$
    Unshipped requests are cancelled. Set $o_t^0=a_t^0$ and $o_t^j=q_t^j$ for $j=1,\ldots,J$. After dispatch, on-hand inventory is $\bar I_t^0=\widetilde I_t^0-\sum_{j=1}^Jq_t^j$ at the CDC and $\bar I_t^j=\widetilde I_t^j$ at each RDC.

    \item \textbf{Pipeline updates and the next-period state.}
    Actual shipments enter the pipeline according to their replenishment lead times. A shipment $o_t^j$ receives a random lead time $L_t^j\in\{1,\ldots,\bar L\}$, giving end-of-period pipeline quantities
    $$
    \bar P_{t,\ell}^j=P_{t,\ell}^j+
    o_t^j\mathbbm{1}_{\{L_t^j=\ell\}}.
    $$
    At the next period boundary, shipments due arrive and the remaining pipeline advances one period:
    $$
    \begin{aligned}
    I_{t+1}^j&=\bar I_t^j+\bar P_{t,1}^j,\\
    P_{t+1,\ell}^j&=\bar P_{t,\ell+1}^j,
    &&1\leq\ell<\bar L,\\
    P_{t+1,\bar L}^j&=0.
    \end{aligned}
    $$
    These updates define the post-arrival state from which the next period begins.
\end{enumerate}

The sample-path cost aggregates the lost-sales, holding, and ordering costs generated by these dynamics. Holding costs apply to end-of-period on-hand and in-transit inventory, $H_t^j=\bar I_t^j+\sum_{\ell=1}^{\bar L}\bar P_{t,\ell}^j$. Let $p_j$ be the lost-sales penalty at RDC $j$, and let $h_j$, $K_j$, and $c_j$ be the holding, fixed-ordering, and variable-ordering cost coefficients at location $j$, respectively. The fixed cost is incurred only when the actual replenishment quantity is positive. For context $\bx$, policy $\bz$, and random input path $\xi$, the total cost is
\begin{equation}
    \label{eqn: inventory_sample_cost}
    C_T(\bz;\bx,\xi)=\sum_{t=1}^T\Biggl[
    \sum_{j=1}^J p_jU_t^j+\sum_{j=0}^J\bigl(h_jH_t^j+
    K_j\mathbbm{1}_{\{o_t^j>0\}}+c_jo_t^j\bigr)
    \Biggr].
\end{equation}
We assign zero terminal value. Together with the state transitions above, this expression fully specifies the sample-path cost used in the simulation.

	\section{Implementation of Inventory Experiments}
\label{app:inventory_experiment_details}

This section provides implementation details for the two inventory experiments. For each setting, we describe the experimental configuration and simulation rules, the benchmark methods, and the performance evaluation.

\subsection{Lost-Sales Experiment}

Experimental configuration.
The lost-sales experiments use the parameters in Table~\ref{tab: settig_lost_sale} for the system studied in Section~\ref{subsec:lost-sales-experiments}. For parallel static SK-CSO, we use simulation budgets
$n\in\{2.5\times10^4,5\times10^4,1\times10^5,2\times10^5,4\times10^5,
8\times10^5\}$
and processor counts $m\in\{1,2,4\}$.

\begin{table}[!b]
		\centering
		\renewcommand{\arraystretch}{0.90}
		\setlength{\aboverulesep}{0.25ex}
		\setlength{\belowrulesep}{0.35ex}
		\small
		\caption{Parameters of the lost-sales system. Costs are measured in common monetary units; lead times and the horizon are measured in periods.}
		\label{tab: settig_lost_sale}
		\vspace{-2pt}
		\setlength{\tabcolsep}{6pt}
		\begin{tabular}{llcc}
			\toprule
			Parameter & Meaning & CDC ($j=0$) & RDCs ($j=1,\ldots,J$) \\
			\midrule
			$T$ & Planning horizon & \multicolumn{2}{c}{60} \\
			$p_j$ & Penalty per unit of lost demand & -- & 120 \\
			$c_j$ & Variable ordering cost per unit shipped & 10 & 10 \\
			$K_j$ & Fixed ordering cost & 1500 & 300 \\
			$h_j$ & Holding cost per unit per period & 1 & 3 \\
			$L_j$ & Replenishment lead time & $\mathcal U\{1,\ldots,5\}$ & 2 \\
			\bottomrule
		\end{tabular}
	\end{table}

Simulation and cost accounting.
Conditional on the context, period demand at RDC $j$ is $D_t^j=\max\{0,Y_t^j\}$, where $Y_t^j$ is normal with mean $\mu_j$ and standard deviation $\sigma_j=\exp(0.945\log\mu_j+0.922)$ calibrated using Tmall demand data. All locations start with zero inventory and no outstanding shipments, and costs accumulate over $T=60$ periods without a terminal credit. A fixed ordering cost is incurred only when the actual replenishment quantity is positive, and the variable ordering cost is charged on the quantity shipped. Holding costs apply to both on-hand and in-transit inventory.

Benchmark implementation.
PTO uses demand and lead-time moments to construct an $(s,S)$ policy:
	$$
	\begin{aligned}
		s
		&=\mathrm E[D]\mathrm E[L]
		+q\sqrt{\mathrm E[L]\mathrm{Var}(D)
			+\mathrm E[D]^2\mathrm{Var}(L)},\\
		S
		&=\mathrm E[D](\mathrm E[L]+T_{\mathrm{ord}})
		+q\sqrt{\mathrm E[L]\mathrm{Var}(D)
			+\mathrm E[D]^2\mathrm{Var}(L)},
	\end{aligned}
	$$
	where $D$ and $L$ denote demand and replenishment lead time at the location under consideration, $q=1.96$ is the service-level safety factor, and $T_{\mathrm{ord}}=3$ is the target ordering interval. We use $\mu_j$ and $\sigma_j^2$ as the demand-moment inputs at RDC $j$, and their sums across RDCs at the CDC. SPSA estimates a search direction using two perturbed simulation evaluations per iteration. We report ten-start SPSA with 300 iterations per start.

Relative cost reductions are averaged over contexts within each macro-replication and then across replications. The shaded bands in Figure~\ref{fig:lost-sales-gap-time} represent the means $\pm 1.96$ standard errors, conditional on the shared contexts. Positive relative cost reductions indicate lower costs than PTO. Figure~\ref{fig:lost-sales-gap-time}(b) reports total computation time for 100 contexts. For SK-CSO, this includes offline simulation, surrogate training, and online policy search. For SPSA, it includes ten-start optimization for each context, including parameter calibration and all simulation evaluations performed during the search.

\subsection{Backlogging Experiment}

Network and context configuration.
Table~\ref{tab:setting_no_fixed_ordering} lists the parameters and context distributions for the backlogging networks in Section~\ref{sec:inventory-applications}, using the notation of the main text. The echelon index $\ell_j$ starts at 1 for the CDC and equals $E$ at a retailer. For $J=2,4,6$, respectively, $(d_{\mathbf z},d_{\mathbf x})$ equals $(3,5),(5,9),(7,13)$ in the 2-echelon systems and $(4,6),(7,11),(10,16)$ in the 3-echelon systems. Context components are drawn independently from continuous uniform distributions, with lead times fixed conditional on the context.

\begin{table}[!b]
		\centering
		\renewcommand{\arraystretch}{0.90}
		\setlength{\aboverulesep}{0.25ex}
		\setlength{\belowrulesep}{0.35ex}
		\small
		\caption{Parameters and context distributions of the backlogging networks. Cost rates are per unit per unit time; lead times are in the same time unit.}
		\label{tab:setting_no_fixed_ordering}
		\vspace{-2pt}
		\setlength{\tabcolsep}{6pt}
		\begin{tabular}{llcc}
			\toprule
			Parameter & Meaning
			& Retailers ($j\in\mathcal L$)
			& Upstream ($j\in\mathcal J\setminus\mathcal L$) \\
			\midrule
			$h_j$ & Holding-cost rate
			& $\ell_j/E=1$ & $\ell_j/E$ \\
			$L_j$ & Replenishment lead time
			& $\mathcal U[0.1,0.25]$ & $\mathcal U[0.1,0.5]$ \\
			$\lambda_j$ & Demand rate
			& 4 & Sum of successors' rates \\
			$p_j$ & Backlog penalty rate
			& $\mathcal U[9,39]$ & 0 \\
			\bottomrule
		\end{tabular}
	\end{table}

Benchmark implementation.
RO determines base-stock levels through a bottom-up sequence of single-variable optimization problems. DA decomposes the distribution network into serial systems and combines their solutions through backorder matching.

Simulation and performance evaluation.
All policies are evaluated over 60 time units with a simulation step of 0.2. Relative cost reductions are first averaged over the 100 common test contexts within each macro-replication. Table~\ref{tab:rong_joint} reports the mean across 10 macro-replications and the half-width of a $95\%$ confidence interval.

\section{Sampling Procedures and Hybrid Extension}\label{app:hybrid_sampling}
This section records the single-model static procedure and gives the hybrid sampling algorithms described in Section~\ref{subsection: adaption}, followed by their numerical evaluation.

\subsection{Single-Model Static Sampling}\label{app:static_sampling}
Algorithm~\ref{alg:sk_cso} is the full-data case of Algorithm~\ref{alg:sk_cso_parallel}, with $m=1$ and $c_m=1$. It also specifies the sampling and fitting steps performed within each processor, using the local budget, allocation, and working covariance in place of their full-data counterparts.

\begin{algorithm}[t]
\caption{SK-Based CSO Algorithm}
\label{alg:sk_cso}
\vspace{3pt}
\begin{algorithmic}[1]
\Require Exogenous context distribution $\mathrm P$, simulation budget $n$, covariance kernel $k$, and noise variance $\sigma^2$
\State Choose $n_{\bx}^{\mathrm{full}}$ and $n_{\bz}^{\mathrm{full}}$ such that $n_{\bx}^{\mathrm{full}} n_{\bz}^{\mathrm{full}}=n$.
\State Draw $n_{\bx}^{\mathrm{full}}$ independent contexts $\mathcal X_n=\{\bx_1,\ldots,\bx_{n_{\bx}^{\mathrm{full}}}\}$ from $\mathrm P$, independently of the response surface and simulation noises.
\State Select $n_{\bz}^{\mathrm{full}}$ decision points $\mathcal Z_n=\{\bz_1,\ldots,\bz_{n_{\bz}^{\mathrm{full}}}\}$ before observing simulation responses (e.g., a regular grid).
\State For every $(\bz,\bx)\in\mathcal Z_n\times\mathcal X_n$, generate a simulation observation $\hat f(\bz;\bx)$.
\State Fit the SK model using Equation~\eqref{eqn:SK_mu_sigma}.
\State\Return $\hat f_n(\bz;\bx)$.
\end{algorithmic}
\end{algorithm}

\subsection{Nonparallel Hybrid Sampling}\label{app:hybrid_nonparallel}
Algorithm~\ref{alg:sk_cso_hybrid} allocates a fraction $\rho\in(0,1]$ of the decision points to initialization and selects the remaining points using an average lower confidence bound (LCB). We require at least one initial decision point. The initialization design and context samples are independent of the response surface and simulation noises.

\begin{algorithm}[!t]
\caption{Hybrid SK-Based CSO Algorithm}
\label{alg:sk_cso_hybrid}
\vspace{3pt}
\begin{algorithmic}[1]
    \Require Exogenous probability distribution $\mathrm P$ for context variable, total simulation budget $n$
    \State \textbf{parameter setting: } choose $n_{\bx}^{\mathrm{full}} n_{\bz}^{\mathrm{full}}=n$, the fraction $\rho\in(0,1]$ of decisions allocated to static sampling, and the hyperparameter $\beta_t$. The choice $\rho=1$ gives the static version.

    \State Generate $n_{\bx}^{\mathrm{full}}$ independent points, $\mathcal{X}_n=\{\bx_1,\bx_2,\dots,\bx_{n_{\bx}^{\mathrm{full}}}\}$, from the context space according to distribution $\mathrm P$
    \State Generate an initial set of $\lfloor\rho n_{\bz}^{\mathrm{full}}\rfloor$ points, $\mathcal{Z}_n=\{\bz_1,\bz_2,\dots,\bz_{\lfloor\rho n_{\bz}^{\mathrm{full}}\rfloor}\}$, in the decision space $\mathcal{Z}$ using a static design (e.g., grid design)
    \State For each decision-context pair $(\bz,\bx)$ in $\mathcal{Z}_n\times \mathcal{X}_n$, generate a simulation observation $\hat{f}(\bz;\bx)$.
    \State Train an SK model: calculate $\hat{f}_{n_{\bx}^{\mathrm{full}}\lfloor\rho n_{\bz}^{\mathrm{full}}\rfloor}(\bz;\bx)$ and $\sigma_{n_{\bx}^{\mathrm{full}}\lfloor\rho n_{\bz}^{\mathrm{full}}\rfloor}(\bz;\bx)$ using Equation \eqref{eqn:SK_mu_sigma}.

\For{$t = \lfloor\rho n_{\bz}^{\mathrm{full}}\rfloor+1$ \textbf{to} $n_{\bz}^{\mathrm{full}}$}
    \State Choose the next sampling decision point by LCB
    \[
    \bz_{t} = \arg\min_{\bz\in\mathcal{Z}} \frac{1}{n_{\bx}^{\mathrm{full}}}\sum_{i=1}^{n_{\bx}^{\mathrm{full}}} \{\hat{f}_{n_{\bx}^{\mathrm{full}}(t-1)}(\bz;\bx_i)-\beta_{n_{\bx}^{\mathrm{full}}(t-1)} \sigma_{n_{\bx}^{\mathrm{full}}(t-1)}(\bz;\bx_i)\}.
    \]
    \State For each decision-context pair in $(\bz_t,\bx_1), (\bz_t,\bx_2),\dots,(\bz_t,\bx_{n_{\bx}^{\mathrm{full}}})$, generate a simulation observation. Retrain the SK model to update $\hat{f}_{n_{\bx}^{\mathrm{full}} t}(\bz;\bx)$ and $\sigma_{n_{\bx}^{\mathrm{full}} t}(\bz;\bx)$.
\EndFor

\State\Return: $\hat{f}_n(\bz;\bx)$.
\end{algorithmic}
\end{algorithm}

During the sequential phase, Algorithm~\ref{alg:sk_cso_hybrid} selects decisions using the average LCB across the sampled contexts. Because the objective is minimized, a low LCB favors decisions with either low predicted cost or high uncertainty, balancing exploitation and exploration. Averaging across contexts directs sampling toward decisions that are useful for the context distribution rather than a single context, while pairing each selected decision with all sampled contexts preserves the Cartesian-product structure of the data.

\subsection{Parallel Hybrid Sampling}\label{app:hybrid_parallel}
We extend the nonparallel procedure to the divide-and-conquer setting by allocating the budget equally across processors. Algorithm~\ref{alg:sk_cso_parallel_hybrid} runs the hybrid procedure on each processor with covariance scaling and averages the local estimates.

\begin{algorithm}[!t]
\caption{Divide-and-Conquer Hybrid SK-Based CSO Algorithm}
\label{alg:sk_cso_parallel_hybrid}
\vspace{3pt}
\begin{algorithmic}[1]
    \Require Exogenous probability distribution $\mathrm P$ for the context variable, total simulation budget $n$
    \State \textbf{parameter setting: } Choose the number of processors $m$ and scaling parameter $c_m\geq1$; choose the local sample sizes $n_{\bx},n_{\bz}$ such that $n_{\bx} n_{\bz}=n/m$; choose $\rho\in(0,1]$ and the sequential sampling parameters as in Algorithm~\ref{alg:sk_cso_hybrid}.

\For{$\ell = 1$ \textbf{to} $m$}
    \State Run Algorithm~\ref{alg:sk_cso_hybrid} with budget $n/m$, replacing the
    full-data sample sizes $(n_{\bx}^{\mathrm{full}},n_{\bz}^{\mathrm{full}})$ with
    $(n_{\bx},n_{\bz})$. Use working covariance $k_m=c_mk$, noise variance $\sigma^2$,
    and fresh independent simulation runs to obtain $\hat f_\ell(\bz;\bx)$.
\EndFor

\State\Return: $\bar f(\bz;\bx)=\sum_{\ell=1}^m \hat{f}_\ell(\bz;\bx)/m$.
\end{algorithmic}
\end{algorithm}

\subsection{Numerical Results}\label{app:hybrid_experiments}
The experiments below use the modified Griewank response and evaluation metric defined in Section~\ref{sec:test-functions}, with 30 macro-replications and 100 common test contexts. Uncertainty is reported as the mean $\pm1.96$ standard errors across macro-replications.

\subsubsection{Nonparallel Hybrid Sampling.}
We compare initialization ratios $\rho\in\{1/6,\allowbreak 2/6,\allowbreak 3/6,\allowbreak 4/6,\allowbreak 5/6,\allowbreak 1\}$ in Algorithm~\ref{alg:sk_cso_hybrid}, with $\rho=1$ as the fully static benchmark, and fix $d_{\mathbf z}=20$ and $d_{\mathbf x}=10$. Target budgets are $n\in\{2.5\times10^4,5\times10^4,1\times10^5,2\times10^5,4\times10^5\}$, and the lower confidence bound (LCB) sampling rule uses $\beta=1$. Table~\ref{tab:seq_cso_main} reports optimality gaps, prediction gaps, and runtime. The prediction gap is the signed relative prediction error at the true optimum. Runtime covers the complete procedure for one macro-replication, excluding hyperparameter tuning.

\begin{table}[!t]
    \centering
    \renewcommand{\arraystretch}{0.85}
    \setlength{\aboverulesep}{0.25ex}
    \setlength{\belowrulesep}{0.35ex}
    \caption{Performance of nonparallel hybrid SK-CSO under different initialization ratios on the modified Griewank response.}
    \label{tab:seq_cso_main}
    \vspace{-2pt}
    \begingroup
    \small
    \setlength{\tabcolsep}{4pt}
    \begin{tabular*}{0.88\textwidth}{@{\extracolsep{\fill}}ccrrr@{}}
        \toprule
        \multirow[c]{2}{*}{Budget $n$} & \multirow[c]{2}{*}{$\rho$} & \multicolumn{2}{c}{Relative gap (\%)} & \multirow{2}{*}{Runtime (s)} \\
        \cmidrule(lr){3-4}
        & & Prediction & Optimality & \\
        \midrule
        \multirow[c]{6}{*}{$2.5 \times 10^4$}
        & $1/6$ & $22.68 \pm 0.53$ & $0.67 \pm 0.08$ & $25.08 \pm 0.22$ \\
        & $2/6$ & $22.10 \pm 0.51$ & $0.88 \pm 0.11$ & $21.98 \pm 0.17$ \\
        & $3/6$ & $23.22 \pm 0.56$ & $1.11 \pm 0.11$ & $18.27 \pm 0.11$ \\
        & $4/6$ & $24.95 \pm 0.55$ & $1.15 \pm 0.13$ & $13.25 \pm 0.11$ \\
        & $5/6$ & $26.96 \pm 0.61$ & $1.99 \pm 0.28$ & $8.63 \pm 0.11$ \\
        & $1$ & $32.41 \pm 0.27$ & $5.77 \pm 1.32$ & $1.69 \pm 0.06$ \\
        \midrule
        \multirow[c]{6}{*}{$5 \times 10^4$}
        & $1/6$ & $22.50 \pm 0.45$ & $0.38 \pm 0.05$ & $44.63 \pm 0.69$ \\
        & $2/6$ & $22.71 \pm 0.49$ & $0.35 \pm 0.04$ & $37.91 \pm 0.21$ \\
        & $3/6$ & $23.19 \pm 0.48$ & $0.46 \pm 0.05$ & $32.54 \pm 0.47$ \\
        & $4/6$ & $23.77 \pm 0.47$ & $0.60 \pm 0.06$ & $24.57 \pm 0.29$ \\
        & $5/6$ & $25.27 \pm 0.42$ & $0.87 \pm 0.11$ & $15.39 \pm 0.13$ \\
        & $1$ & $31.66 \pm 0.28$ & $1.64 \pm 0.20$ & $1.88 \pm 0.04$ \\
        \midrule
        \multirow[c]{6}{*}{$1 \times 10^5$}
        & $1/6$ & $21.65 \pm 0.41$ & $0.15 \pm 0.02$ & $89.70 \pm 1.99$ \\
        & $2/6$ & $22.13 \pm 0.42$ & $0.14 \pm 0.02$ & $74.87 \pm 0.41$ \\
        & $3/6$ & $22.38 \pm 0.40$ & $0.20 \pm 0.03$ & $66.11 \pm 1.29$ \\
        & $4/6$ & $23.17 \pm 0.42$ & $0.31 \pm 0.03$ & $50.01 \pm 1.00$ \\
        & $5/6$ & $24.99 \pm 0.41$ & $0.53 \pm 0.06$ & $29.44 \pm 0.39$ \\
        & $1$ & $31.33 \pm 0.29$ & $0.73 \pm 0.11$ & $2.32 \pm 0.02$ \\
        \midrule
        \multirow[c]{6}{*}{$2 \times 10^5$}
        & $1/6$ & $22.11 \pm 0.33$ & $0.07 \pm 0.01$ & $193.62 \pm 0.84$ \\
        & $2/6$ & $22.09 \pm 0.34$ & $0.07 \pm 0.01$ & $188.86 \pm 5.04$ \\
        & $3/6$ & $22.65 \pm 0.32$ & $0.11 \pm 0.02$ & $151.12 \pm 0.69$ \\
        & $4/6$ & $23.37 \pm 0.31$ & $0.17 \pm 0.02$ & $119.23 \pm 0.50$ \\
        & $5/6$ & $25.02 \pm 0.29$ & $0.26 \pm 0.02$ & $78.04 \pm 2.03$ \\
        & $1$ & $30.78 \pm 0.20$ & $0.31 \pm 0.04$ & $3.29 \pm 0.02$ \\
        \midrule
        \multirow[c]{6}{*}{$4 \times 10^5$}
        & $1/6$ & $21.84 \pm 0.35$ & $0.04 \pm 0.01$ & $522.75 \pm 2.45$ \\
        & $2/6$ & $22.60 \pm 0.34$ & $0.04 \pm 0.01$ & $536.22 \pm 18.43$ \\
        & $3/6$ & $21.96 \pm 0.35$ & $0.06 \pm 0.01$ & $479.14 \pm 16.24$ \\
        & $4/6$ & $23.04 \pm 0.32$ & $0.09 \pm 0.01$ & $353.14 \pm 1.85$ \\
        & $5/6$ & $24.99 \pm 0.29$ & $0.13 \pm 0.02$ & $221.72 \pm 1.19$ \\
        & $1$ & $30.40 \pm 0.19$ & $0.16 \pm 0.02$ & $6.11 \pm 0.09$ \\
        \bottomrule
    \end{tabular*}
    \endgroup
\end{table}
Table~\ref{tab:seq_cso_main} provides three insights into the choice of initialization ratio $\rho$. First, allocating more samples to static initialization generally reduces runtime in the reported configurations. At $n=4\times10^5$, increasing $\rho$ from $2/6$ to $5/6$ reduces runtime from 536.22 to 221.72 seconds, while the mean gap only rises from $0.04\%$ to $0.13\%$. Second, more sequential refinement can improve decision quality at an additional runtime cost. At $n=2.5\times10^4$, reducing $\rho$ from $5/6$ to $1/6$ lowers the mean gap from $1.99\%$ to $0.67\%$, but increases runtime from 8.63 to 25.08 seconds. Across the tested budgets, $\rho=1/6$ or $2/6$ yields the smallest mean gap among the hybrid configurations, whereas $\rho=5/6$ is consistently the fastest. This pattern suggests allocating more samples to sequential refinement when decision accuracy takes priority over runtime. Third, the allocation should be evaluated by the quality of the resulting decisions as well as its computational cost, rather than by objective-value prediction accuracy alone. At $n=2.5\times10^4$, $\rho=2/6$ has a smaller mean prediction gap than $\rho=1/6$ ($22.10\%$ versus $22.68\%$), yet a larger mean optimality gap ($0.88\%$ versus $0.67\%$).

\begin{table}[!t]
    \centering
    \renewcommand{\arraystretch}{1.1}
    \setlength{\aboverulesep}{0.25ex}
    \setlength{\belowrulesep}{0.35ex}
    \caption{Comparison of the static and hybrid divide-and-conquer SK-based CSO algorithms.}
    \label{tab:dc_parallel_seq_griewank_accuracy}
    \vspace{2pt}
    \begingroup
    \setlength{\tabcolsep}{4pt}
    \makeatletter
    \Gscale@div\comparisonTableScale{\textwidth}{\staticResultsWidth}
    \makeatother
    \scalebox{\comparisonTableScale}{%
        \begin{tabular}{@{}ccrrrr@{}}
            \toprule
            \multirow{2}{*}{Budget $n$} & \multirow{2}{*}{Processors $m$}
            & \multicolumn{2}{c}{Static D\&C} & \multicolumn{2}{c}{Hybrid D\&C} \\
            \cmidrule(lr){3-4}\cmidrule(lr){5-6}
            & & \shortstack{Relative\\Optimality Gap (\%)} & Runtime (s) & \shortstack{Relative\\Optimality Gap (\%)} & Runtime (s) \\
            \midrule
            \multirow{6}{*}{$2^{15}$}
            & $1$ & $10.84\pm1.86$ & $0.09\pm0.00$ & $1.54\pm0.15$ & $7.23\pm0.03$ \\
            & $2$ & $25.79\pm3.18$ & $0.06\pm0.01$ & $1.76\pm0.25$ & $4.12\pm0.02$ \\
            & $4$ & $44.43\pm0.61$ & $0.04\pm0.00$ & $1.54\pm0.26$ & $2.28\pm0.01$ \\
            & $8$ & $49.96\pm0.08$ & $0.11\pm0.03$ & $1.45\pm0.20$ & $1.41\pm0.01$ \\
            & $16$ & $50.05\pm0.00$ & $0.49\pm0.01$ & $1.37\pm0.15$ & $0.98\pm0.01$ \\
            & $32$ & $50.05\pm0.00$ & $0.77\pm0.01$ & $2.49\pm0.35$ & $0.64\pm0.01$ \\
            \midrule
            \multirow{6}{*}{$2^{16}$}
            & $1$ & $2.27\pm0.23$ & $0.25\pm0.01$ & $0.82\pm0.09$ & $14.79\pm0.08$ \\
            & $2$ & $4.46\pm0.43$ & $0.12\pm0.01$ & $0.89\pm0.16$ & $7.40\pm0.03$ \\
            & $4$ & $14.10\pm1.51$ & $0.07\pm0.01$ & $0.64\pm0.06$ & $4.13\pm0.03$ \\
            & $8$ & $40.51\pm1.27$ & $0.06\pm0.01$ & $0.72\pm0.07$ & $2.34\pm0.01$ \\
            & $16$ & $49.79\pm0.14$ & $0.11\pm0.01$ & $0.65\pm0.08$ & $1.80\pm0.01$ \\
            & $32$ & $50.05\pm0.00$ & $1.01\pm0.01$ & $1.02\pm0.11$ & $1.00\pm0.01$ \\
            \midrule
            \multirow{6}{*}{$2^{17}$}
            & $1$ & $0.66\pm0.08$ & $0.53\pm0.01$ & $0.42\pm0.06$ & $35.29\pm0.13$ \\
            & $2$ & $0.94\pm0.09$ & $0.24\pm0.01$ & $0.39\pm0.05$ & $15.13\pm0.07$ \\
            & $4$ & $1.95\pm0.21$ & $0.14\pm0.02$ & $0.34\pm0.04$ & $7.52\pm0.03$ \\
            & $8$ & $6.54\pm0.50$ & $0.09\pm0.01$ & $0.47\pm0.06$ & $4.19\pm0.03$ \\
            & $16$ & $26.11\pm2.52$ & $0.09\pm0.01$ & $0.66\pm0.07$ & $2.77\pm0.02$ \\
            & $32$ & $46.95\pm0.44$ & $0.16\pm0.01$ & $0.87\pm0.10$ & $1.82\pm0.01$ \\
            \midrule
            \multirow{6}{*}{$2^{18}$}
            & $1$ & $0.27\pm0.03$ & $1.58\pm0.04$ & $0.19\pm0.02$ & $102.65\pm0.34$ \\
            & $2$ & $0.35\pm0.04$ & $0.56\pm0.02$ & $0.18\pm0.02$ & $37.50\pm0.12$ \\
            & $4$ & $0.46\pm0.06$ & $0.28\pm0.02$ & $0.19\pm0.02$ & $16.22\pm0.05$ \\
            & $8$ & $1.09\pm0.12$ & $0.16\pm0.01$ & $0.21\pm0.02$ & $8.27\pm0.03$ \\
            & $16$ & $2.86\pm0.39$ & $0.13\pm0.01$ & $0.27\pm0.03$ & $4.81\pm0.05$ \\
            & $32$ & $8.99\pm1.04$ & $0.15\pm0.01$ & $0.38\pm0.04$ & $2.85\pm0.02$ \\
            \midrule
            \multirow{6}{*}{$2^{19}$}
            & $1$ & $0.18\pm0.01$ & $5.98\pm0.15$ & $0.10\pm0.01$ & $372.23\pm2.74$ \\
            & $2$ & $0.15\pm0.01$ & $1.52\pm0.03$ & $0.11\pm0.01$ & $104.97\pm0.51$ \\
            & $4$ & $0.15\pm0.02$ & $0.59\pm0.01$ & $0.09\pm0.01$ & $38.21\pm0.10$ \\
            & $8$ & $0.25\pm0.02$ & $0.32\pm0.03$ & $0.09\pm0.01$ & $16.58\pm0.04$ \\
            & $16$ & $0.48\pm0.06$ & $0.22\pm0.02$ & $0.13\pm0.01$ & $8.53\pm0.05$ \\
            & $32$ & $1.13\pm0.13$ & $0.21\pm0.01$ & $0.23\pm0.02$ & $4.98\pm0.03$ \\
            \bottomrule
    \end{tabular}}
    \endgroup
\end{table}

\subsubsection{Hybrid Sampling with Divide-and-Conquer.}
We compare Algorithm~\ref{alg:sk_cso_parallel} with the hybrid Algorithm~\ref{alg:sk_cso_parallel_hybrid} at common nominal budgets and processors. Both use $d_{\mathbf z}=20$, $d_{\mathbf x}=10$, one observation per training point, five optimization starts per context including zero, $m\in\{1,2,4,8,16,32\}$, and $n\in\{2^{15},\ldots,2^{19}\}$. The hybrid method uses $\rho=5/6$ and LCB sampling with $\beta=1$ in batches of at most ten decisions. We choose $\rho=5/6$ because it gives the shortest runtime among the hybrid configurations at every budget in Table~\ref{tab:seq_cso_main}, while keeping the mean gap below $1\%$ at budgets of $5\times10^4$ and above. Table~\ref{tab:dc_parallel_seq_griewank_accuracy} reports relative optimality gaps (\%) and computational times (seconds).

Table~\ref{tab:dc_parallel_seq_griewank_accuracy} yields three findings on combining hybrid sampling with divide-and-conquer. First, hybrid sampling accommodates more partitions while maintaining a small mean gap. At $n=2^{18}$, the largest tested $m$ with a mean gap below $1\%$ is 32 for the hybrid method, compared with 4 for the static method. Hybrid sampling also gives lower mean gaps at every tested number of local models at the smallest budget, although excessive partitioning still incurs a substantial accuracy loss. Thus, the scope for partitioning depends on both the budget and the local modeling and sampling configuration. Second, parallelization reduces the local training burden while retaining similar observed accuracy. At $n=2^{19}$, increasing $m$ from 1 to 8 reduces parallel hybrid runtime from 372.23 to 16.58 seconds, while the mean gaps remain close ($0.10\%$ and $0.09\%$, respectively), alleviating the computational burden in Table~\ref{tab:seq_cso_main}. Third, further partitioning offers additional savings at an accuracy cost: at the same budget, increasing $m$ from 8 to 16 lowers runtime from 16.58 to 8.53 seconds, approximately $48.6\%$, while the gap rises from $0.09\%$ to $0.13\%$. The processors used should therefore reflect the budget, required accuracy, and computational constraints.

\end{document}